 \documentclass[preprint,5p,times,number]{elsarticle}

\usepackage{amssymb}
\usepackage{lipsum}
\usepackage{float}
\usepackage{amsthm}
\usepackage{amsmath}
\usepackage{amssymb}
\usepackage{lineno}
\usepackage{multirow}
\usepackage{url}
\usepackage{xcolor}
\usepackage{siunitx}
\usepackage{enumitem}
\setlist[itemize]{itemsep=0pt, topsep=0pt}
\usepackage[colorinlistoftodos]{todonotes}

\begin{document}
\begin{frontmatter}


\title{Design and fabrication of a low energy recoil tracker (ALERT) for the CLAS12 spectrometer at Jefferson Laboratory}


\author[label1]{Julien Bettane}
\author[label1]{Lucien Causse}
\author[label1]{Gabriel Charles}
\author[label5]{Thomas O'Connor}
\author[label5]{Whitney Armstrong\corref{cor1}}
\cortext[cor1]{Corresponding author: \texttt{warmstrong@anl.gov}}
\author[label1]{Raphaël Dupré\corref{cor2}}
\cortext[cor2]{Corresponding author: \texttt{raphael.dupre@ijclab.in2p3.fr}}
\author[label3]{Nathan Baltzell}
\author[label4]{Martine Bony}
\author[label4]{Amal Contamine}
\author[label6]{Gail Dodge}
\author[label1]{Mathieu Ehrhart}
\author[label4]{Christian Fayard}
\author[label1]{Carlos Domingues Goncalves}
\author[label5]{Kawtar Hafidi}
\author[label6]{Mohammad Hattawy}
\author[label1]{Thierry Hourat}
\author[label1]{Miktat Imre}
\author[label4]{Frédéric Jouve}
\author[label5]{Henry Klest}
\author[label5]{Sangbaek Lee}
\author[label2]{Corentin Levard}
\author[label7]{Irakli Mandjavidze}
\author[label1]{Bernard Mathon}
\author[label3]{Marc McMullen}
\author[label4]{Marie-Lise Mercier}
\author[label5]{Zein-Eddine Meziani}
\author[label3]{Robert Miller}
\author[label2]{Katia Mocellin}
\author[label1]{Sébastien Olmo}
\author[label1]{Mathieu Ouillon}
\author[label8]{Michael Paolone}
\author[label5]{Noémie Pilleux}
\author[label1]{Viktoriya Sergeyeva}
\author[label3]{Stepan Stepanyan}
\author[label1]{Félix Touchte-Codjo}
\author[label1]{Rong Wang}
\author[label5]{Zhiwan Xu}

\affiliation[label1]{organization={Université Paris-Saclay, CNRS, IJCLab},
             city={Orsay},
             postcode={91405},
             country={France}}

\affiliation[label5]{organization={Argonne National Laboratory},
             city={Argonne},
             postcode={IL 60439},
             country={United States of America}}
             
\affiliation[label3]{organization={Thomas Jefferson National Accelerator Facility},
             city={Newport News},
             postcode={VA 23606},
             country={United States of America}}

\affiliation[label6]{organization={Old Dominion University},
             city={Norfolk},
             postcode={VA 23529},
             country={United States of America}}

\affiliation[label2]{organization={Mines Paris, Université PSL, CNRS, CEMEF},
             city={Sofia-Antipolis},
             postcode={06904},
             country={France}}

\affiliation[label7]{organization={Université Paris-Saclay, CEA, Département de Physique Nucléaire},
             city={Gif-sur-Yvette},
             postcode={91191},
             country={France}}

\affiliation[label4]{organization={Université Clermont Auvergne, CNRS, LPCA},
             city={Aubière},
             postcode={63178},
             country={France}}

\affiliation[label8]{organization={New Mexico State University},
             city={Las Cruces},
             postcode={New Mexico 88003},
             country={United States of America}}

\begin{abstract}
A low energy recoil tracker (ALERT) was developed to detect low-energy nuclear fragments in the center of the CLAS12 spectrometer at Jefferson Laboratory. ALERT is composed of a hyperbolic drift chamber and a time-of-flight scintillator array, enabling precise tracking and particle identification while minimizing pile-up effects.
The AHDC is made of aluminum wires arranged in 21 layers with a stereo angle. The ATOF system, composed of plastic scintillators, provides time-of-flight and energy loss measurements, to obtain precise particle identification. The mechanical design ensures structural integrity and minimal material interference.
This article details the design of the detector and lays out the mechanical studies, gas simulations, prototyping, and beam test that validated this design. Then, we present the assembly procedures and the final mechanical performances of the detector.

\end{abstract}

\end{frontmatter}


\section{Introduction}

In the past two decades, new types of experiments have been carried out at the Jefferson laboratory (JLab) continuous electron beam accelerator facility (CEBAF) requiring the simultaneous measurement of low energy ($\sim$ MeV) nuclei and high energy ($\sim$ GeV) particles~\cite{CLAS:2011qvj,CLAS:2017udk}. These measurements were performed using small radial time projection chambers (RTPC) placed directly around a straw target~\cite{Fenker:2008zz,Dupre:2017upj,Albayrak:2024vcy} together with the CEBAF large acceptance spectrometer (CLAS)~\cite{CLAS:2003umf,Burkert:2020akg}. This choice of configuration was driven by two main constraints, the lack of space available at the center of the experiment to detect nuclear fragments and the need to keep the material budget low to not degrade the performance of the spectrometer placed behind to detect high energy particles.

The RTPC experiments were largely successful for their own measurements~\cite{CLAS:2011qvj,CLAS:2017udk}, but two limitations were identified to extend these measurements to next generation experiments. First, event's pile-up is a limiting factor for the luminosity of such experiments. Although the electronics can take more data, at high luminosity it becomes very difficult to differentiate between real and accidental coincidences of the high energy particles and the nuclear fragments. Second, the energy deposits are small in such a gaseous detector, which leads to insufficient differentiating power for particle identification. This was not an issue for previous measurements, where other constraints existed to avoid contamination from unwanted channels. However, new measurements were proposed that require the ability to identify the precise isotope of the nuclear fragment~\cite{Armstrong:2017wfw,Armstrong:2017zcm,Armstrong:2017zqr}. Resolving these two issues was the main driver in developing a new detector concept, which we named a low energy recoil tracker (ALERT).

The ALERT concept is based on a wire chamber and a scintillator array in combination inside the 5~T solenoid magnet of CLAS12~\cite{Burkert:2020akg} to detect nuclear fragments. The wire chamber has two important advantages. First, the drift distance is reduced to the cell size of the wire chamber, which drastically reduce the drift time and thus the pile-up. Second, the outer radial space is freed, thus leaving space to add scintillators for time-of-flight and energy measurements. The time precision of the scintillators as well as the energy measurement will further reduce the pile-up probability and provide excellent particle identification capabilities. 

 The detector concept, together with a wide scientific program, was proposed to the JLab program advisory committee~\cite{Armstrong:2017wfw,Armstrong:2017zcm,Armstrong:2017zqr}. It was approved in 2017 and the experiment ran successfully in 2025. In this article, we present the detector and our findings during its development. In the next section, we present the choices and the motivations made regarding the main characteristics of the detector. Then, a section is dedicated to the handling of gas in and around the detector. It is followed by a section focused on the wires, their installation and their impact on the detector's mechanical structure. Follows a section about the different prototypes built to validate all the technical choices. Finally, we comment on the assembly of the detector and its behavior during the run from the mechanical stand point. Calibration methods, detector performances, resolution, and particle identification will be presented in a subsequent article.

\section{Overview of ALERT}

\subsection{Drift chamber}

The design of the ALERT hyperbolic drift chamber (AHDC) is driven by several constraints. It is placed right around the target in the CLAS12 5~T magnetic field. It is important that the drift chamber cell size is minimized to allow as many measurements as possible along the short track of the slow nuclear fragments ($\sim 60$ MeV/c protons) and, as we discussed before, to minimize the drift time. The wires are placed almost in the same axis as the beam ($z$-direction) with stereo angles to obtain the position of the hits in this direction.

\begin{figure}[tp]
   \centering
   \includegraphics[width=0.9\linewidth]{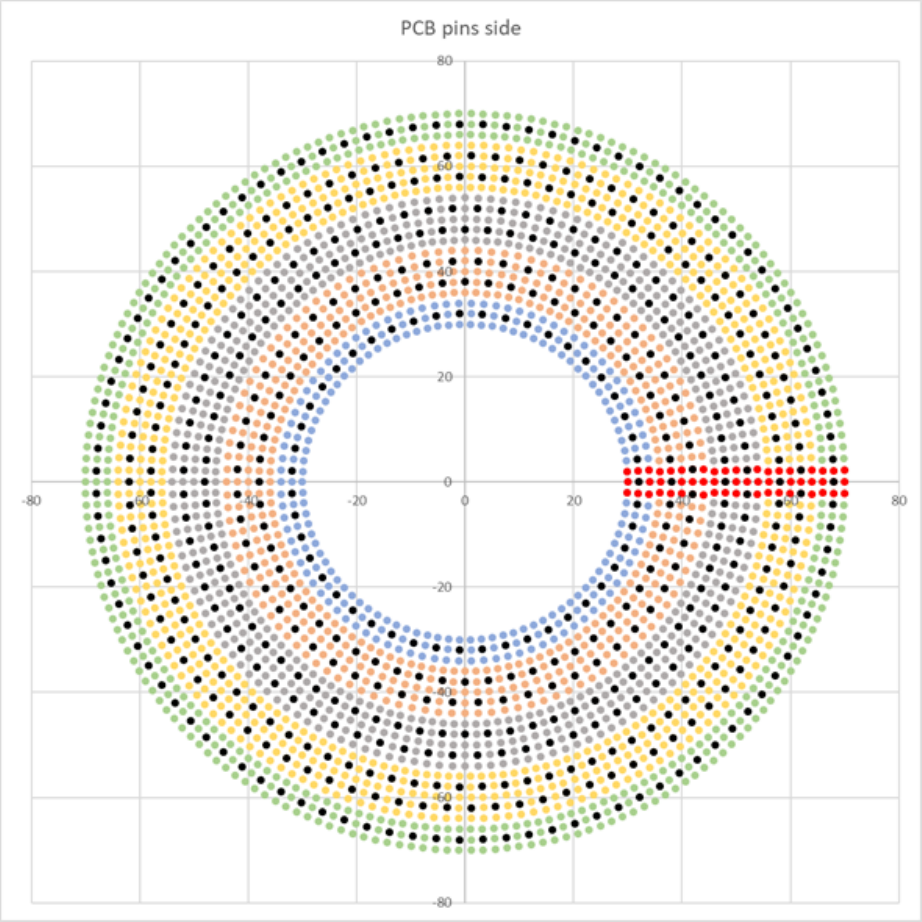}
   \caption{Layout of the wires in the AHDC, upstream view. The sense wires are represented in black and the guard wires are colored by superlayer.}
   \label{fig:upstream}
\end{figure}

Our early assembly tests showed that a 2~mm spacing between wires was achievable. This spacing allows for 21 layers of wires between the radii of 30 and 70~mm, as shown in Fig. \ref{fig:upstream}. The smallest unit of the drift chamber is the cell, composed of 9 wires; the central wire of each cell, represented in black, is the anode readout wire, while the cathode wires are grounded guard wires. In the figure, we observe the 572 signal wires in black and the grouping of the superlayers (all wires with the same stereo angle) in various colors. The superlayer structure reduces the number of guard wires as each layer with signal wires shares a line of guard wires with the layer above or below. In total, 3026 wires are strung in the detector leading to a density of 24 wires/cm$^2$.

Such a large number of wires creates important mechanical constraints on the detector in the $z$ axis. To reduce the load on the detector and keep the material budget of the detector as low as possible,  we chose to use lighter wires than the most common gold plated tungsten wires. After some study of carbon wires in drift chamber~\cite{Charles:2017idy}, we decided to use the more commonly used aluminum wires (see \cite{BaBar:2001yhh} for instance). We determined that to sustain electrostatic forces at a maximum of 2000~V and limit the wire sag to less than 20~µm the minimal mechanical tension to apply on a 30~µm aluminum wire is 10~g. We determined that this wire size and tension should be mechanically achievable (see below more discussion and studies of the mechanical properties of the wires).

\begin{figure}[tp]
    \centering
    \includegraphics[width=1\linewidth]{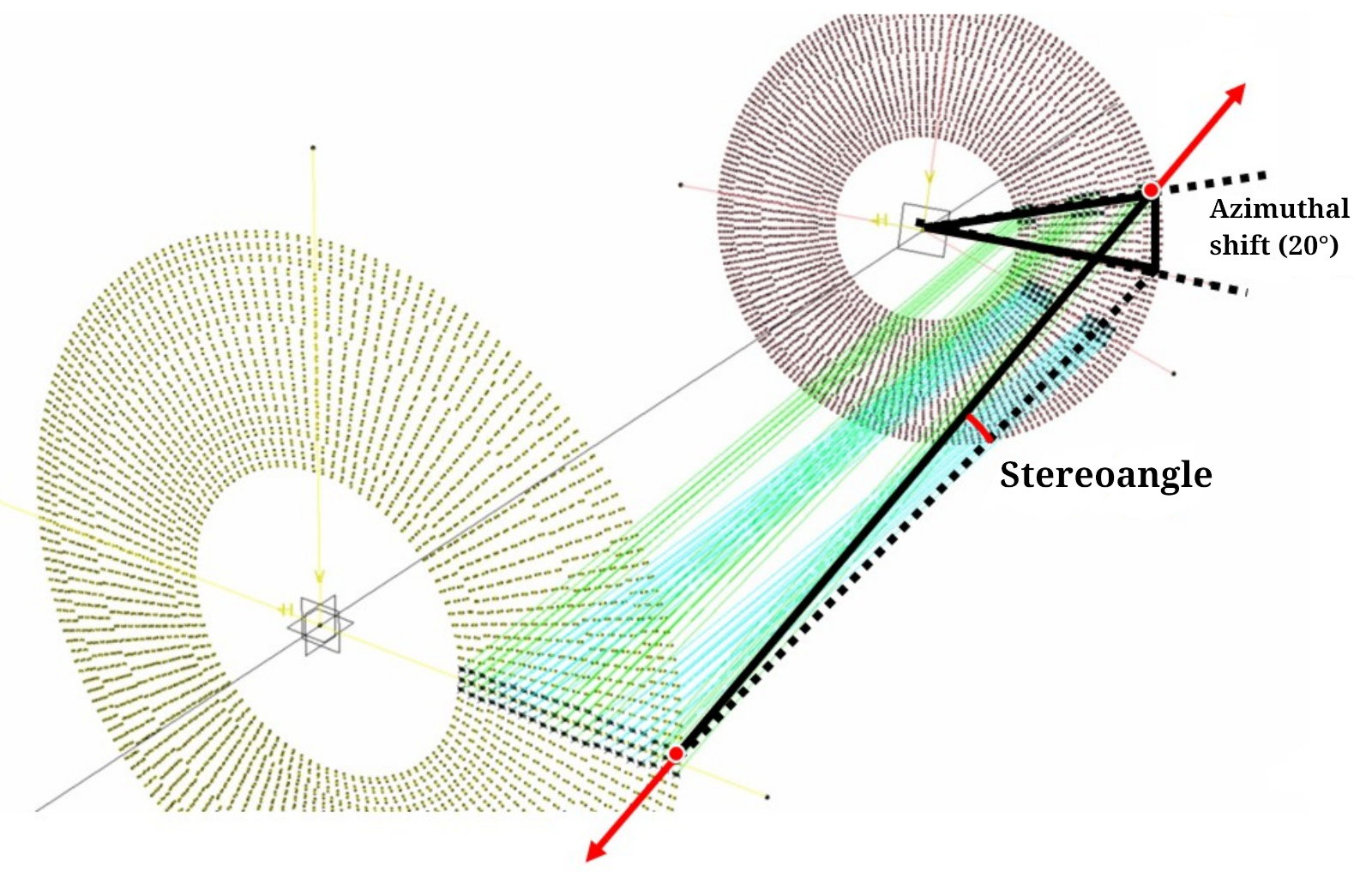}
    \caption{Schematic of a sample of wires in the AHDC to illustrate the stereo angle between the wires.
    \label{fig:stereoangle}}
\end{figure}

In order to reconstruct the coordinate along the beam axis, the wires are installed with an azimuthal angle shift of +20 or -20 degrees around the beam axis, as illustrated in the Fig.~\ref{fig:stereoangle}. This configuration results in stereo angles between the wires ranging from 3.8 degrees between the two first superlayers to 7.4 degrees between the last two. The angle was chosen to ensure a resolution along the beam axis that allows a track reconstruction compatible with a vertex resolution lower than 1~cm along the beam axis.

\subsection{Time of Flight}

The ALERT time of flight (ATOF) detector forms a faceted cylinder around the 
AHDC. The inner diameter of the cylinder is 156~mm and it is 280~mm long. The 
mid-plane of the ATOF coincides with that of the AHDC and the two detectors are 
coaxial.  The ATOF detector is composed of EJ-204 plastic scintillator in two 
different shapes with trapezoidal cross sections: (i) inner bars spanning the 
length of the detector and 2.9~mm thick, and (ii) the outer wedges which 
subtend the same polar angle as each bar but are 1/10 the length and 2~cm 
thick.  There are 60 scintillator bars and 600 scintillator wedges in total.  
Each bar scintillator was matched with  10 wedge scintillators spanning the 
length of the bar. Both bar and wedge scintillators were diamond milled with a 
6-degree taper.

\begin{figure}[tp]
    \centering
    \includegraphics[width=1\linewidth]{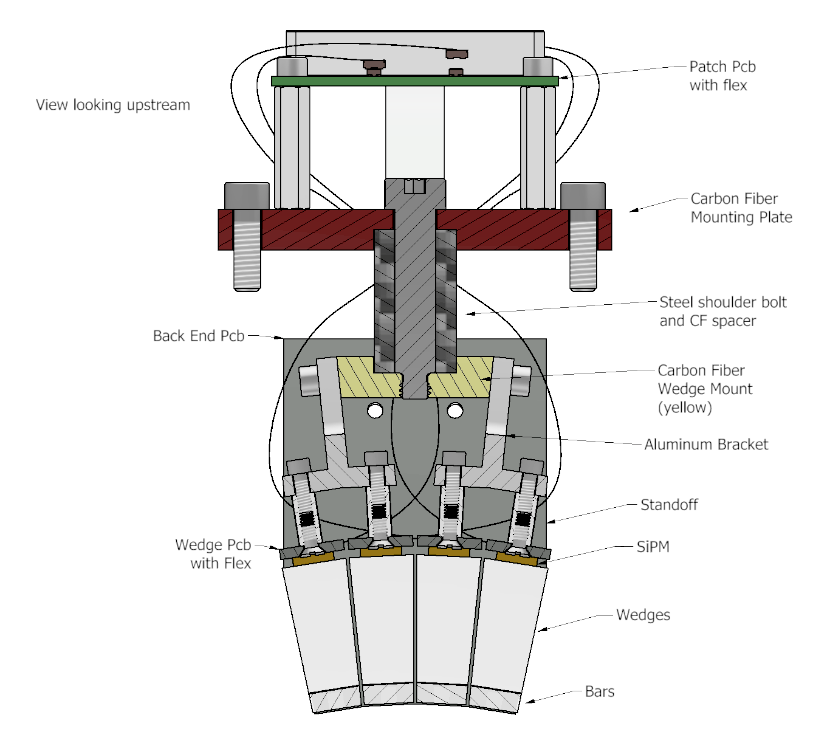}
    \caption{ATOF Module Components (Front End PCB not shown)
}
    \label{fig:ATOFmodule}
\end{figure}

The construction of the ATOF subsystem was split into 15 module assemblies, 
each consisting of 4 bar and 40 wedges. Groups of ten wedges were placed 
end-to-end to form a row and wrapped in reflector. Each wedge was cut to 
27.75~cm in length, leaving a slight gap between wedges in the same row for 
reflective foil cut to the same trapezoidal cross section. There are 4 
scintllator rows per module, each row with a matching bar. The scintillation 
light is readout by SiPMs glued to the scintillators with EJ-500 optical epoxy.
Each scintillator bar has a SiPM epoxied at each end to readout the light and 
mechanically hold the bar in place. The bar scintillators were not wrapped with 
reflective foil to reduce the impact of energy loss on low energy helium nuclei. 
Each wedge scintillators was 
glued to the SiPM on the outer diameter of the detector which also mechanically 
held the row in place. The SiPMs were surface mounted to printed circuit boards 
which form part of the module assembly shown in Fig.~\ref{fig:ATOFmodule}. 

  \subsection{Mechanical overview}
  
\begin{figure*}[tp]
    \centering
    \includegraphics[width=1\linewidth]{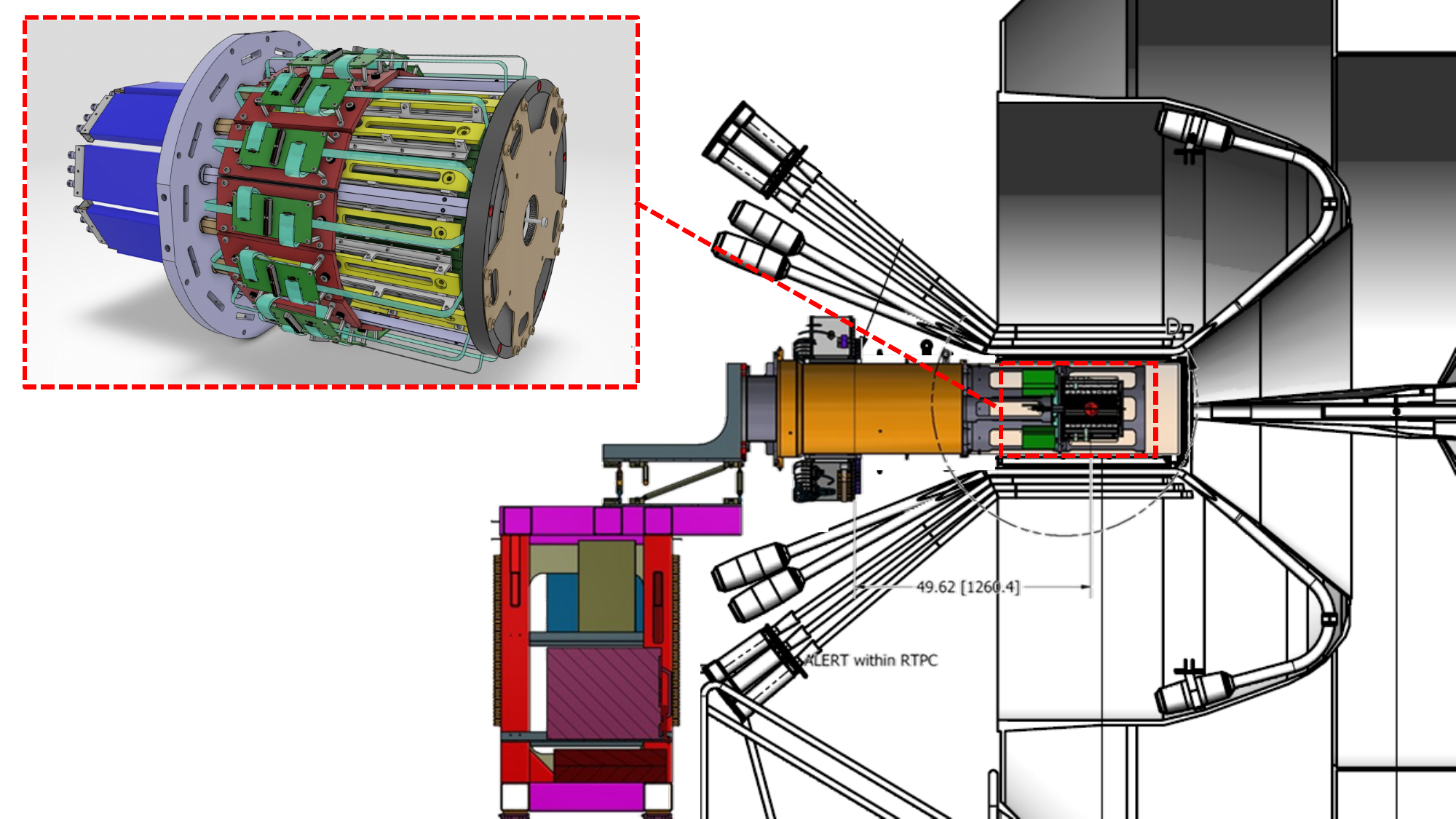}
    \caption{The ALERT detector on its mechanical structure inserted in the CLAS experiment. In this representation, the beam arrives from the left, the preexisting CLAS12 elements are depicted in Grey.}
    \label{fig:Positioning CLAS}
\end{figure*}

The ALERT detectors are contained in a cylinder of 41~cm in diameter and 55~cm in length with the beam as the main axis. In order to be placed at the center of the CLAS12 solenoid, the detectors are held on a long arm mounted on a cart on rails Fig.~\ref{fig:Positioning CLAS}). The arm is attached to the AHDC upstream plate.

\begin{figure}[tp]
    \centering
    \includegraphics[width=1\linewidth]{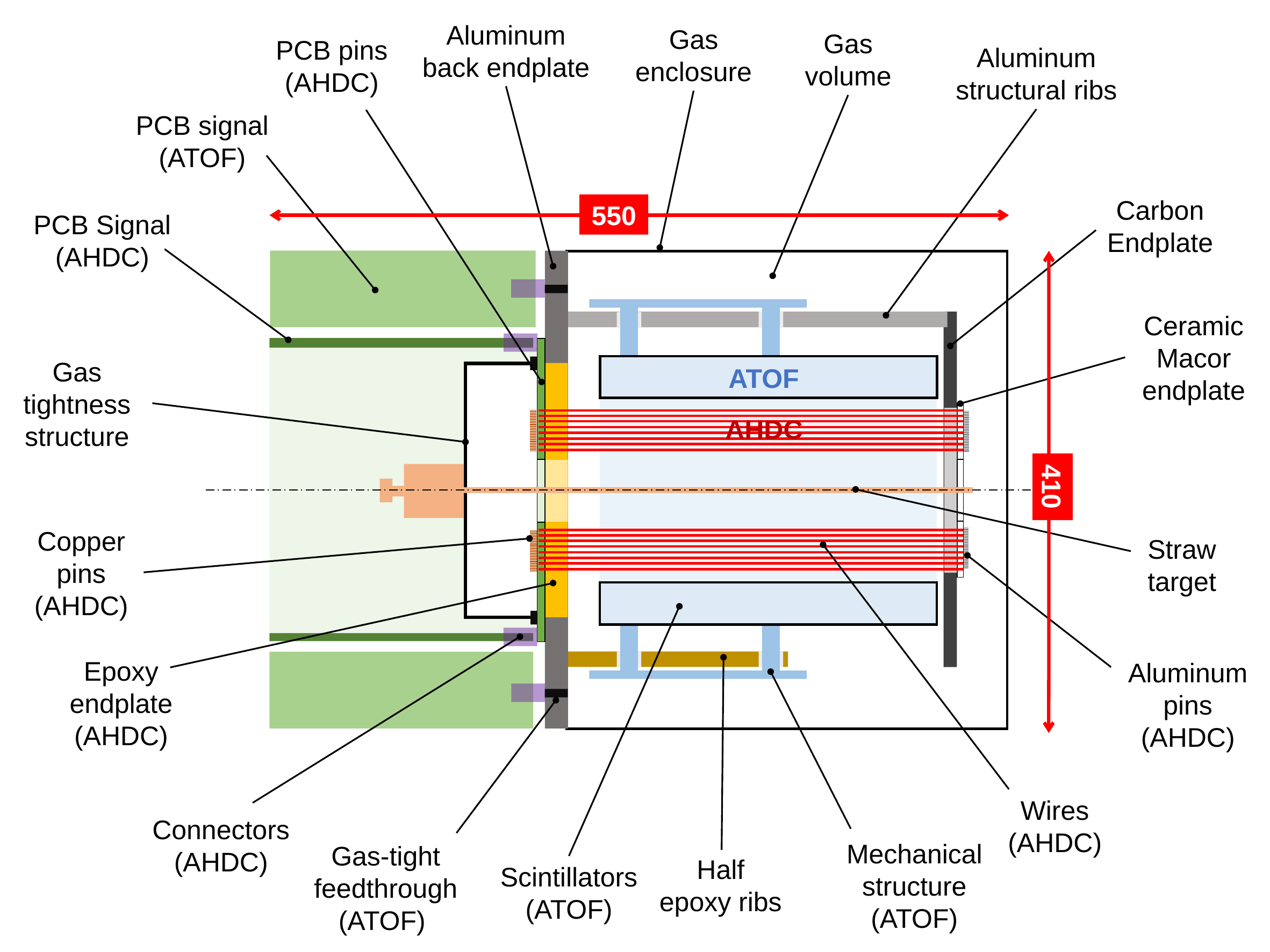}
    \caption{Schematic of the main mechanical components of the ALERT detector with the beam coming from the left.}
    \label{fig:ALERT Overview}
\end{figure}

All the main components of the ALERT detector are described in Fig.~\ref{fig:ALERT Overview}. The wires of the AHDC are stretched between a PCB upstream and a ceramic (Macor\textregistered) downstream plate. The plates are held together by five structural aluminum ribs that provide rigidity under compression. Between aluminum ribs, two epoxy ribs starting on the downstream plate and ending at half length of the detector hold 3 ATOF modules.
The upstream plate is made of aluminum, it is significantly thicker as no charged particles are detected in this direction. Ceramic was chosen on the other end for rigidity and to reduce material as scattered electrons and other particles detected by CLAS12 will go through it.

\section{Drift chamber studies}

\subsection{Gas choice and drift simulations}

For the choice of the gas, we wanted a light gas to reduce energy loss. Thus, Helium based mixtures with usual quenchers for helium (CO$_{2}$, C$_2$H$_6$ and C$_4$H$_{10}$) were explored in most details. Eventually, it was much simpler to avoid flammable gases, so we settled on CO$_{2}$. 

\begin{figure}[tp] 
    \centering
    \includegraphics[width=0.95\linewidth]{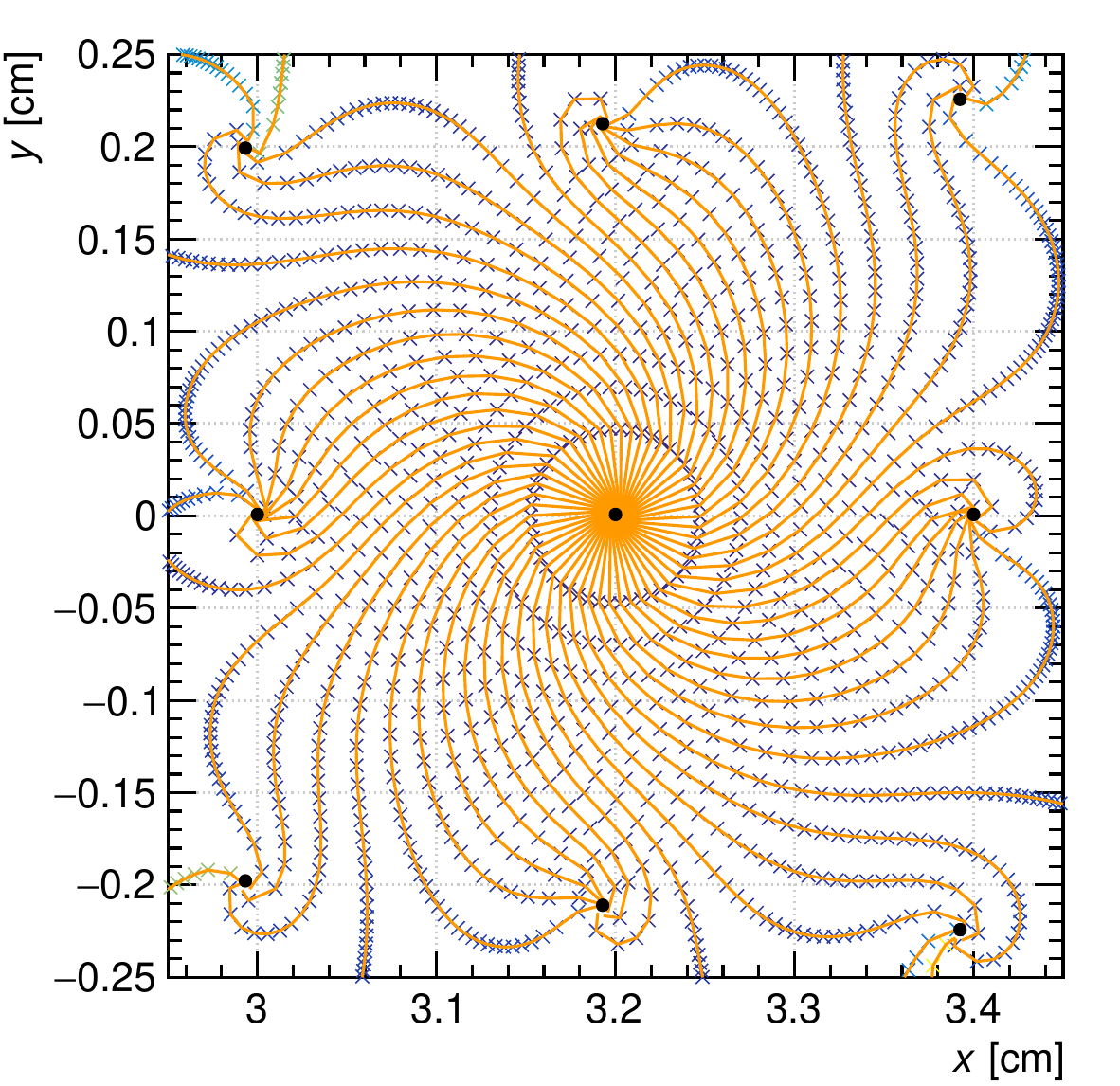}
    \caption{Simulation of a single cell of the AHDC with \textsc{Garfield++}. The gas is a mix of helium and CO2 (in 80/20 proportion) with a bias of 1.5~kV, and a magnetic field of 5~T. The lines indicate the drift paths of electrons with crosses spaced every 5~ns of drift time.}
    \label{fig:AHDC:Drift}
\end{figure}

\begin{figure}[tp] 
    \centering
    \includegraphics[width=0.95\linewidth]{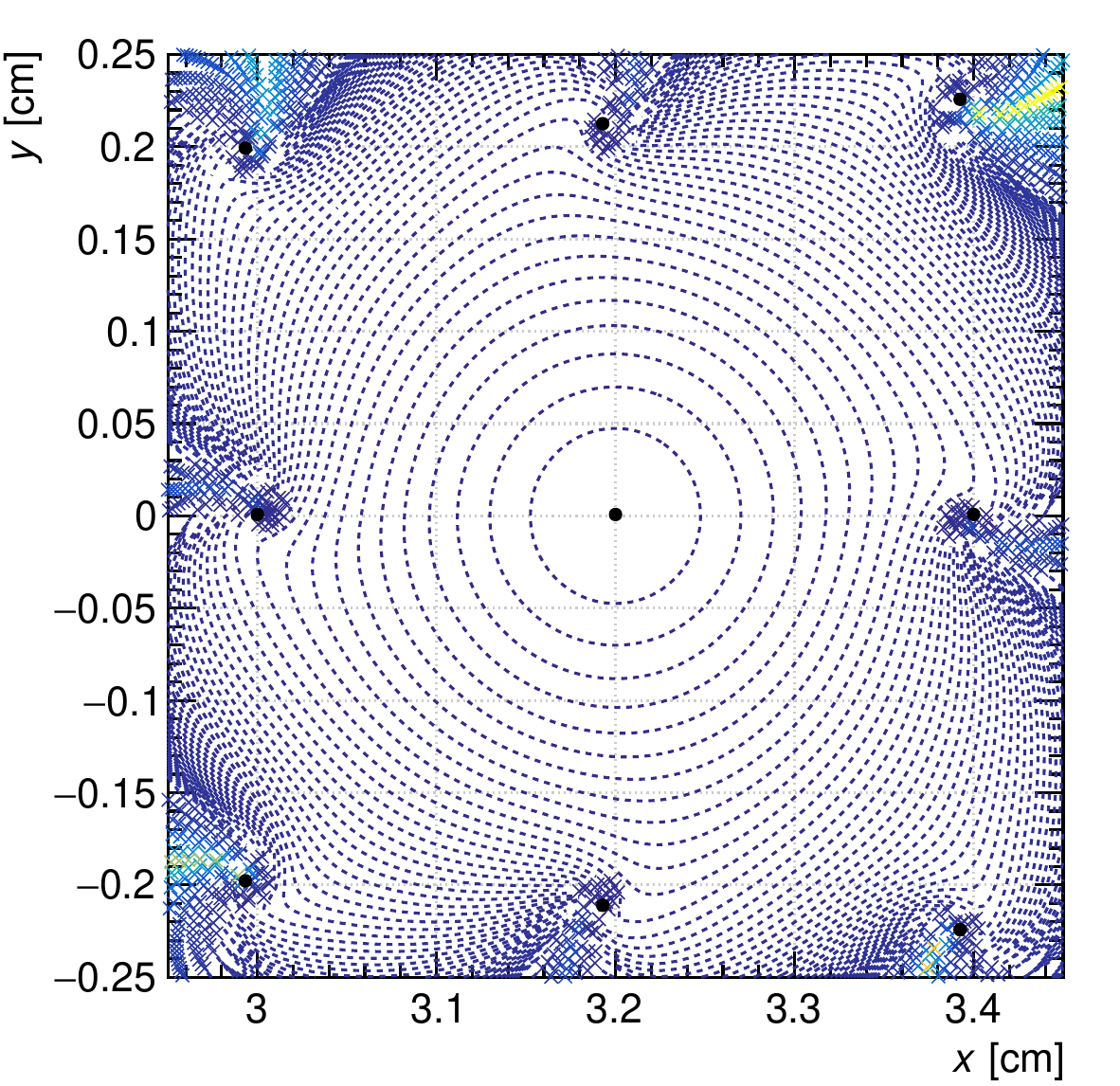}
    \caption{Simulation of a single cell of the AHDC with \textsc{Garfield++}. The gas is a mix of He and CO2 (in 80/20 proportion) with a bias of 1.5~kV and a magnetic field of 5~T. The dash lines indicate the isochrone lines in steps of 5~ns.}
    \label{fig:AHDC:Isochrones}
\end{figure}

We validated the geometry, wire size and gas mixture choices with \textsc{Garfield++} calculations~\cite{Garfield}. These calculations are simplified as we simulate a single cell of the chamber and assume infinite length of the wire. We are not expecting these to have major effects except on the borders of the detectors. Fig.~\ref{fig:AHDC:Drift} and~\ref{fig:AHDC:Isochrones} show the simulations of drift paths and drift speeds for an He/CO$_2$ in 80/20\%  gas mixture. The strong effect of the magnetic field on the drift paths of the electrons is visible. However, the isochrone lines remain largely circular in most of the cell while not too close from the guard wires. This is important to ensure that their will be no directional bias with the time to distance correspondence when we will reconstruct tracks in the chamber.

The simulation indicates a maximum drift time around 200~ns, which is well within our design goal. Finally, the 30~µm wires allowed to reach a gain of a 1000 without issue, which was deemed largely sufficient to detect the highly ionizing low energy nuclear fragments that we want to measure.

\subsection{Readout and polarization}

The wires are connected from the upstream side only, where they are crimped on pins inserted in metalized holes of a PCB. The pins were soldered on the PCB before mounting without flux\footnote{Some pins had to be replaced and were not soldered at all to avoid damaging already installed wires. We did not notice any difference in behavior of these channels.}. The PCB is connected through nine 64-channel connectors to an equal number of connector boards with spark protection and decoupling circuits. To properly hold the maximum 2~kV between ground and readout pins, the PCB was thoroughly cleaned before use, as we had many issues with prototypes. Moreover, the connecting boards were coated in isolation varnish to limit the chances of sparks. We did not apply this method to the PCB with the pin because of concern of outgassing in the chamber. In order to minimize the impact of possible broken wire during the experiment, each of the decoupling board was distributed over 3 distinct high voltage channels. Finally, after the decoupling boards, the signal is deported via 2~m long microcoaxial cables to DREAM front end boards \cite{DREAM:manual}. This is done because of space and magnetic field constraints in direct proximity to the solenoid in which the chamber is installed. 

\subsection{Gas system}

To prevent gain and drift time shifts due to atmospheric pressure variations during the data taking, we developed a constant pressure gas system. This is achieved by keeping the detector slightly over-pressured (1060~mbar). This pressure is maintained by controlling the gas flow with a mass flow controller (MFC). The gas returning from the AHDC goes directly to a 12~L buffer tank with two absolute pressure transducers. A controller reads the pressure in the buffer tank and controls the MFCs as well as an exhaust fan to maintain the pressure constant. An over pressure bubbler is located after the MFC before the chamber to protect the detector in case of excessive pressure.

\begin{figure}[tp]
    \centering
    \includegraphics[width=\linewidth]{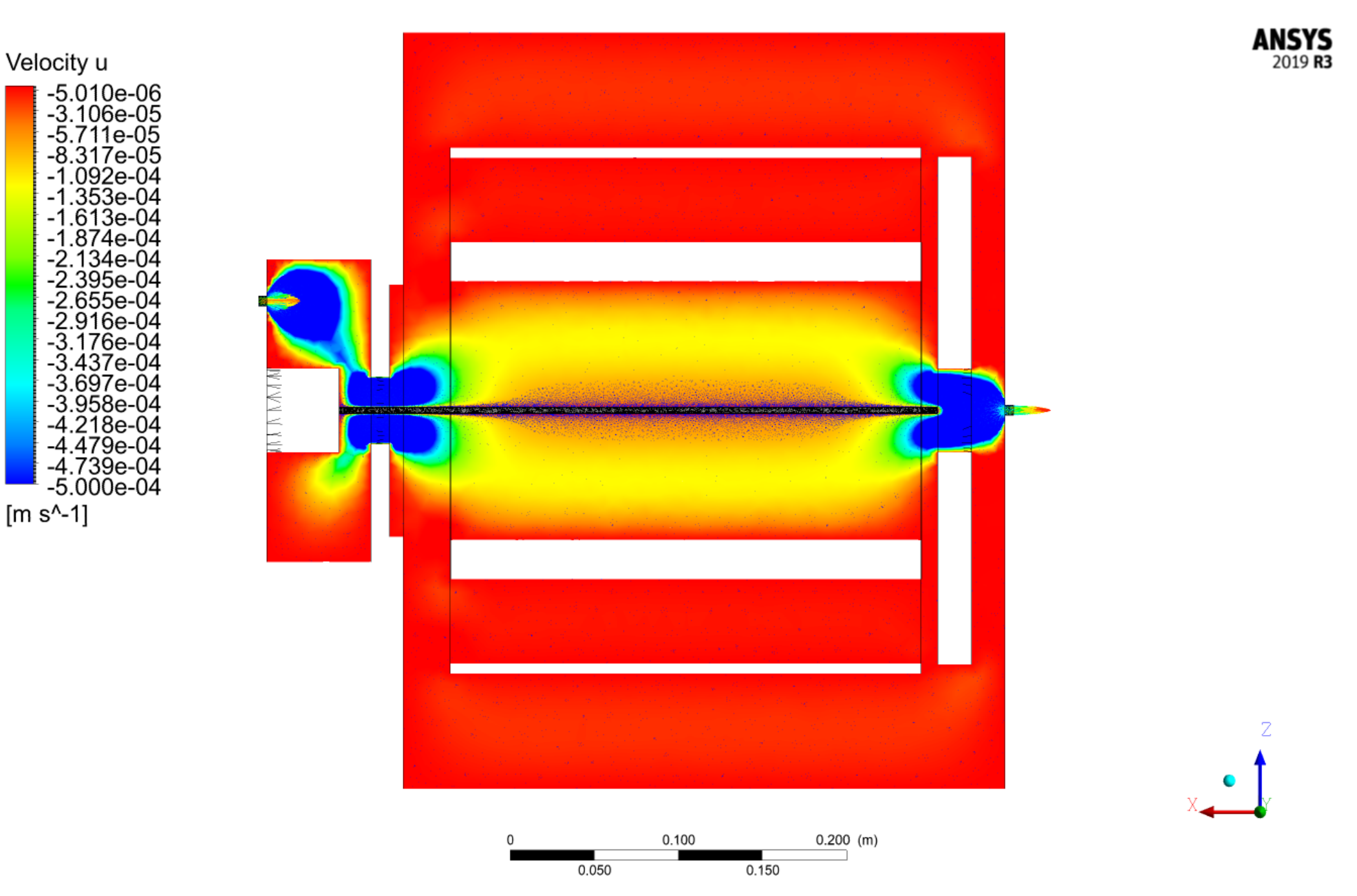}
    \caption{Gas flow simulation with \textsc{ANSYS} in the ALERT detector.}
    \label{fig:figfront}
\end{figure}

The gas enclosure is made of a thin polyamide film to minimize the quantity of material. It surrounds both the drift chamber and the time-of-flight system to avoid placing any material between the two detectors. This creates a complex geometry in which the drift gas is propagated. Thus, we ran a gas flow simulation to optimize the positioning of the gas inlet and outlet, and to check the gas circulation in the active parts of the detector. In this simulation, we used a gas flow of 10~L/h and both inlet and outlet had a diameter of 6~mm. We observe in Fig.~\ref{fig:figfront} that the replacement of the gas is homogeneous in the area of the drift chamber with a gas movement $\sim 0.1$~mm/s. The gas flow is much slower, almost stagnant, on the outer layers where structural parts and PCBs for the time-of-flight system are installed (see Fig.~\ref{fig:ALERT Overview}). In this configuration, the time to replace the entire volume of the active area of the detector is expected to be about 2~hours. For practical reasons, the exhaust was slightly modified and made out of a gas pipe pierced with holes installed in the shape of a ring around the beam on the downstream end.

\subsection{Study of the wire}


We chose to use 30~µm diameter aluminum wires for both signal and guard wires. The aluminum is AlMg5 or Al5356 known for being one of the strongest aluminum alloy. However, different delivery batches of the wire from California Fine Wire Co (CFW) had inconsistent results with our prototypes. Two main issues were identified, wires breaking during crimping and wires breaking a few hours or a few days after their installation. This led us to further study the mechanical properties of the wires and to work with the supplier to obtain the right material properties.

For our usage, it is critical that the wire remains in the elastic deformation region during all the installation process. To avoid any issue with electrostatic forces and sag, it was determined that at least 10~g of tension is necessary. We decided to use 12~g for safety, but because the wires installed first needs over-tension (this process will be detailed below), the wires had to hold 15~g of tension. Moreover, it is of common practice to not go higher than 75\% of the elastic limit to avoid any problem, such that the wire needs to be remain in its elastic regime up to 18~g of tension.

\begin{figure}[tp]
    \centering
    \includegraphics[width=1\linewidth]{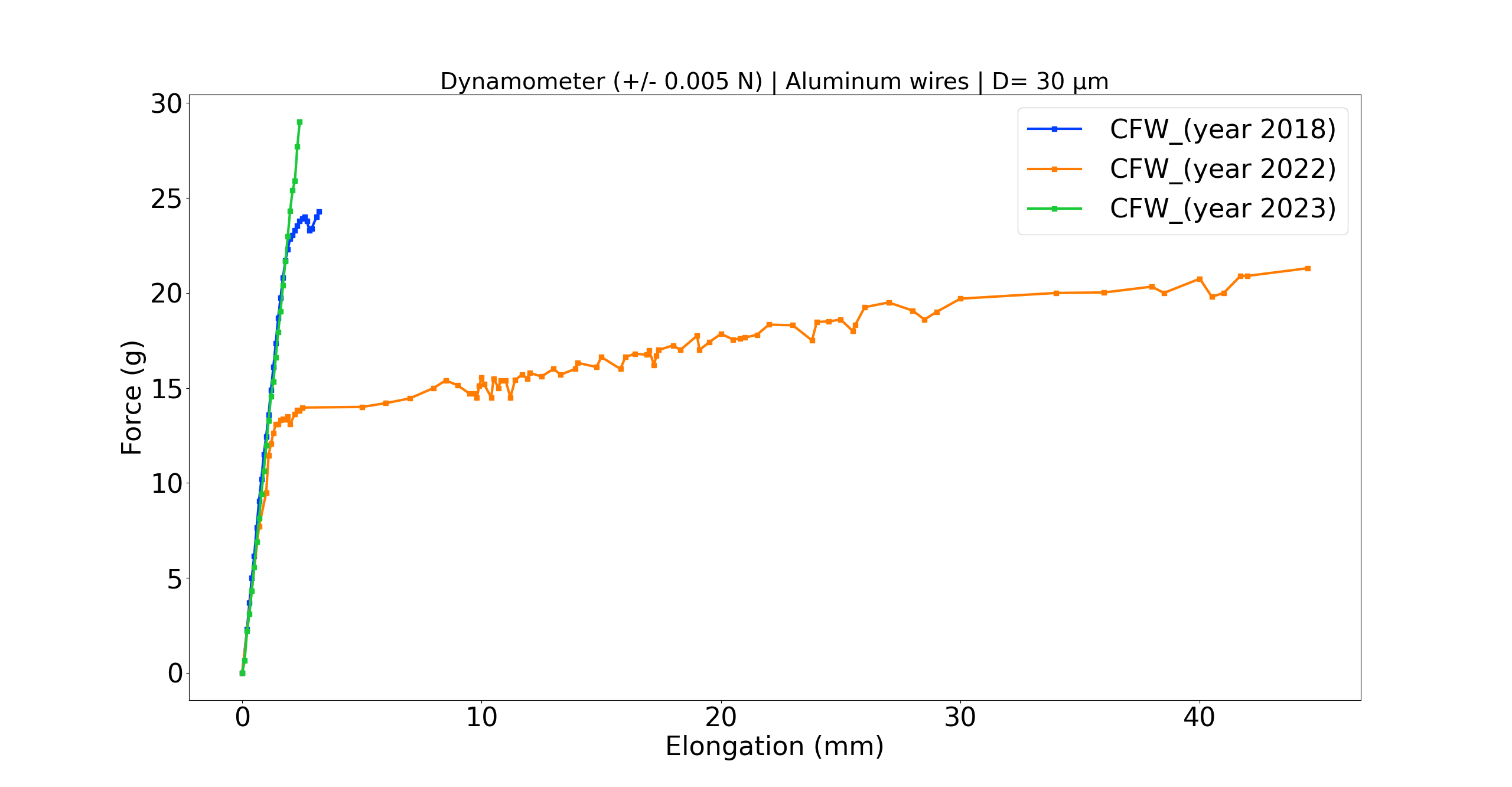}
    \caption{Comparison of the deformation of the different wires, measured through their elongation, when tension is applied to them (in grams). }
    \label{fig:Comparison of the mechanical properties of the wires}
\end{figure}

Tests to evaluate the mechanical performance of different wires were performed. During the tests, the wire is crimped on one side, the other side is attached to a high precision dynamometer (0.005~N resolution) mounted on a micrometric table. The initial length of the wire is 30 cm, then it is stretched until its breaking point. The results are presented in Fig.~\ref{fig:Comparison of the mechanical properties of the wires}. Three wires were tested, all from CFW, labeled by their order year: 2018, 2022, and 2023. Significant mechanical differences appear between the wires despite their identical radii and shape (observed with a scanning electron microscope) and their identical atomic composition (tested with energy-dispersive X-ray spectroscopy). The differences can be attributed to different heat treatments, but the company did not communicate details to us on this topic.

The CFW-2022 wire shows a plateau at 14~g, likely due to the "Portevin–Le Chatelier" effect, known to affect the Al-Mg alloy. The observed plastic instabilities, typical of the effect, result from the interaction between dislocations and magnesium precipitates in the aluminum matrix. This phenomenon is the cause of the inconsistent results we obtained when crimping this wire under tension. The elastic limit differs also between the 2018 and 2023 wires, but both were found to be working for our application. The 2023 wire was eventually used for the construction of the ALERT drift chamber.

\subsection{Wire Crimping}

Several methods to keep the wires under tension were studied: welding, gluing, and crimping. We rapidly came to the conclusion that crimping would be the most practical. The wires are crimped in small tubes, that we call pins in the following. 
Given the criticality of the application and the specific requirements of cold forming processes, we refined and optimize the joining process. The process is based on plastic deformation and it relies on irreversible deformation and residual stresses that ensure component retention through friction and geometrical interlocking. Previous studies  have highlighted the importance of parameters such as crimp depth and crimp length. The results suggest that for thin wires ($<$150 \si{\micro\meter}), flat jaws are preferable, whereas for thicker wires, grooved jaws enhance retention without causing excessive damage~\cite{Petitprez2013}.

\begin{figure}[tp]
    \centering
    \includegraphics[width=1\linewidth]{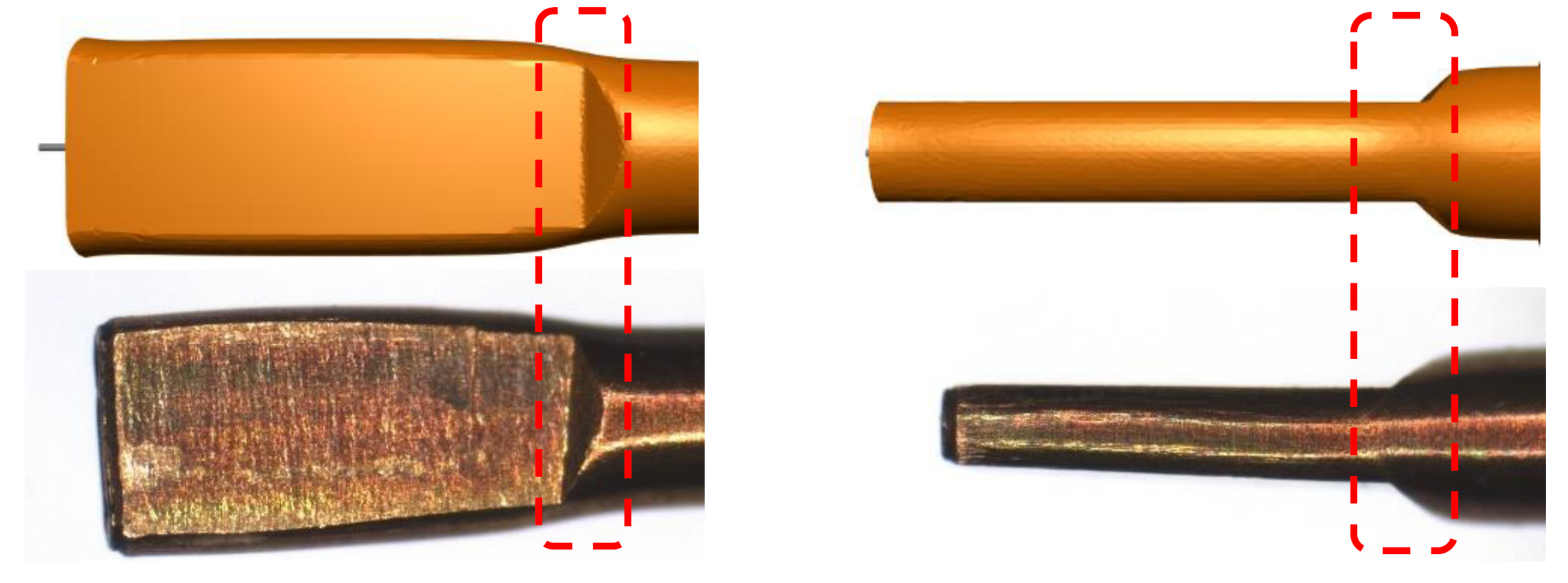}
    \caption{Comparison of the simulated (top) to the experimental (bottom) imprint of the jaws of the plier on the pins.}
    \label{fig:Imprint of the jaws}
\end{figure}

A numerical model of the crimping operation was created for our specific case and was fed with results from experimental tests. Tests consist in elongating the wire until it breaks using specific jaws able to pull the wire without damaging it. Additional measurements were made such as the flattening of the pin. The numerical model was then compared with finite element analysis with \textsc{FORGE} as shown in Fig.~\ref{fig:Imprint of the jaws}~\cite{Mocellin20142018}. Together, the model and finite element analysis include key variables to study the kinematics of the different tools as well as the plastic deformation in both the connectors and wires~\cite{Fayolle2007,Fayolle201479}.

\begin{figure}[tp] 
    \centering
    \includegraphics[width=\linewidth]{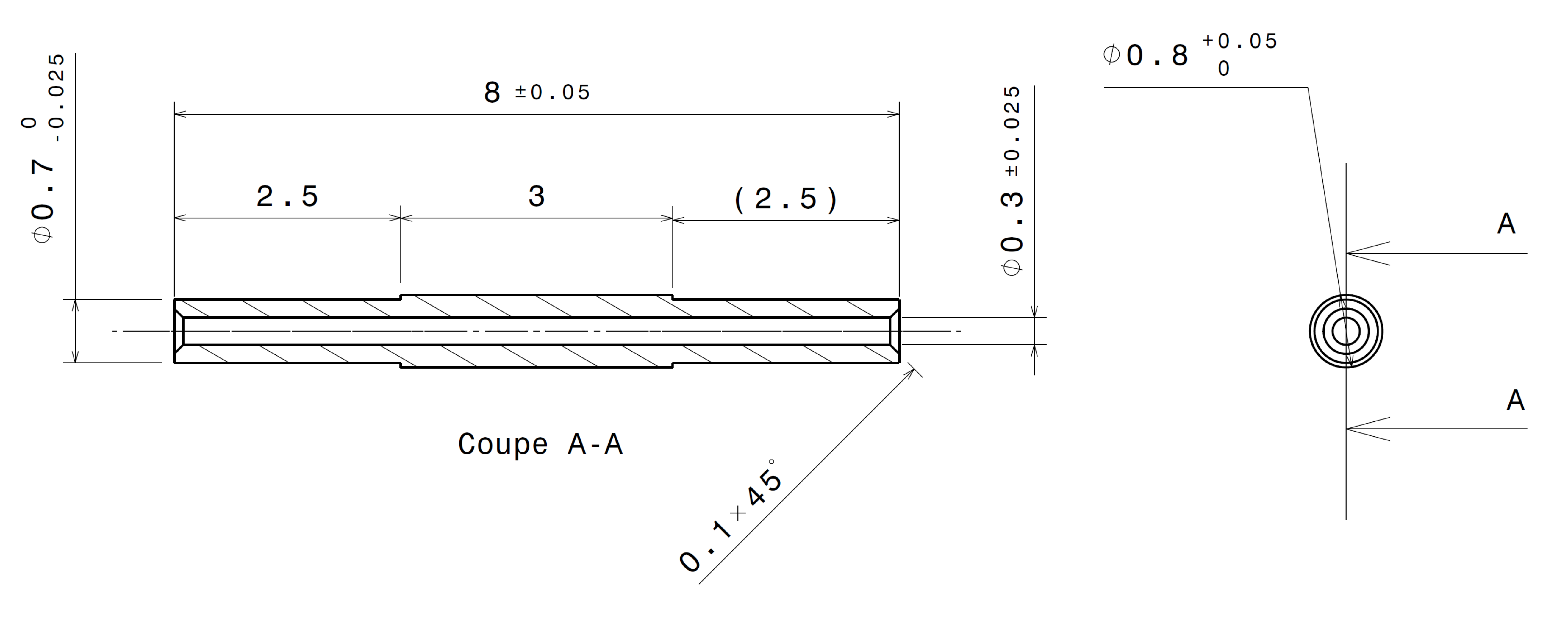}
    \caption{Copper pin drawing (back part, PCB side)}
    \label{fig:pin}
\end{figure}

\begin{figure}[tp]
    \centering
    \includegraphics[width=1\linewidth]{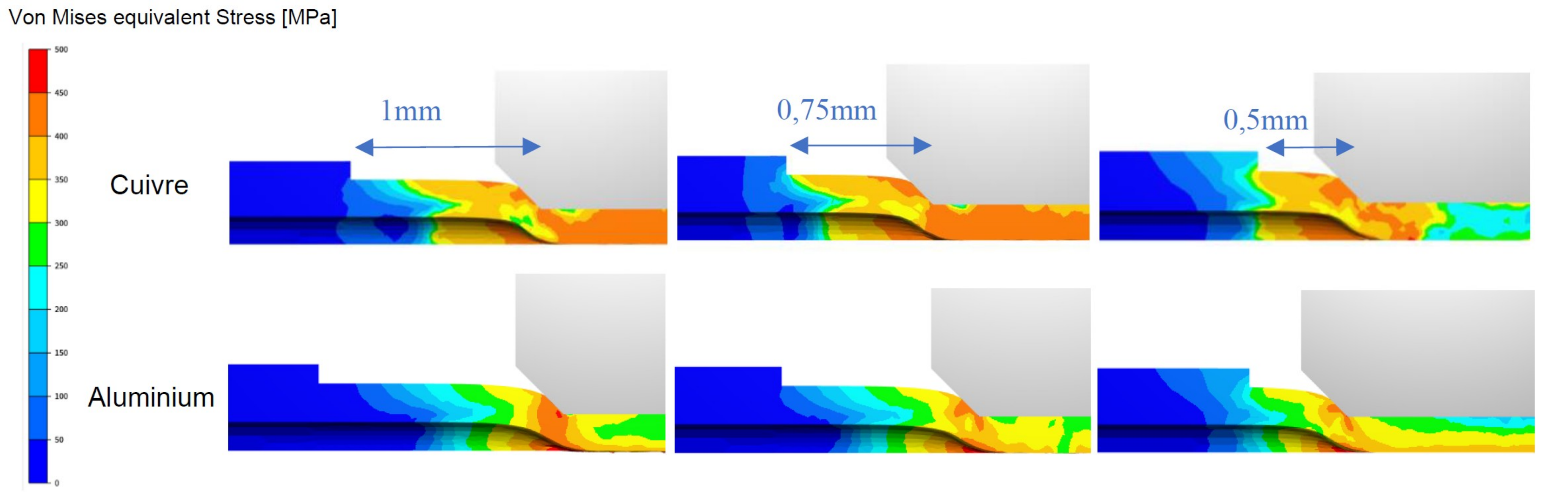}
    \caption{Equivalent stress observed for a 0.38 mm crimping height, as a function of the tool position}
    \label{fig:Equivalent stress}
\end{figure}

Two types of pins are used, the downstream pins are made of aluminum (AlMg$_3$), to reduce the material budget in the part of the detector traversed by other particles of interest, while the upstream pins are made of copper (C97 or CuNiPb1P). The pins, shown in Fig.~\ref{fig:pin}, were designed as small as possible to allow their installation. The pins were manufactured through precision turning. To reduce manufacturing costs, the total length of the pin was reduced as much as possible. The minimum distance between the tool and the shoulder of the pin was set to 0.5 mm as finite element simulations, shown in Fig.~\ref{fig:Equivalent stress}, confirmed that this spacing does not significantly alter stress distribution. The length of crimped part was reduced to 2~mm on the aluminum sleeve and 3~mm on the copper pins to facilitate their soldering on the PCB.

The crimping height was also optimized with simulations compared to data. In the case of copper, a residual compression height between 0.40 mm and 0.37 mm appears to be optimal. For crimping on aluminum sleeves, the only available data suggest that the crimping should be performed strictly below 0.40 mm. To make sure we would stay below these limits, even if the tools were to experience some wear, we set our pliers to 0.35~mm.

Finally, in the simulation, the jaws of the pliers move vertically, while in practice, non negligible longitudinal force (\textit{i.e.} in the length of the pin) appear when both the pin and the pliers are attached on a structure. This finding led to an adaptation of the guiding system of the mechanized pliers to reduce the impact on the detector’s flange and to preserve the wire during assembly. By allowing more freedom of movement, we avoid the build up of this force during the crimping.

\subsection{Wire Tension}

As described above, the targeted tension for the wires is 12~g and the total number of wires for the AHDC is 3026. This is corresponding to approximately 36~kg on each endplate. As the wires are mounted layer after layer, the tension of the first layers is affected by the deformation of the structure from subsequent ones. To ensure the required tension on every wire, it is necessary to apply an initial overtension. There are two options for the overtension: overtension on the structure or overtension on the wires. We decided to use the latter for practical reasons.

For the calculation of the required overtension, the five aluminum ribs are considered extremely rigid. This conclusion is based on a finite element analysis which predicts a 10~µm contraction of the ribs under 36~kg. The deformations of the two endplates are considered to dominate the overall deformation of the structure.

The calculations rely on an analytical stress analysis~\cite{McDonaldStepped1996,McDonaldOvertense1996}. The initial tension applied to each wire is adapted so that it gradually converges to the desired final tension on every wire, taking into account the wire’s elasticity and Young’s modulus. In our case, the analytical calculation is based on the standard formulas for flat circular plates of constant thickness~\cite{Roark}.

The stereo angle introduces an additional component to the force due to the projection of the wire tension along the angle \( \alpha \), as illustrated in Fig.~\ref{fig:stereoangle}. This projected component generates a torsional load on the structure. Our calculations have demonstrated that the torsion force induced by the stereo angle is negligible. Consequently, to simplify the analytical calculations, only the axial component of the force is considered.

To further simplify the problem, the mechanical tension of a single wire is considered too small to deform the supporting structure. In the model, the tension is applied by grouping entire layer of wires. Consequently, each wire retains the tension applied during stringing of a layer, but this tension decreases as additional layers are installed during assembly.

The real geometry of the plate includes over 3000 holes with a diameter of 0.7 mm. Roark’s formulas~\cite{Roark} are derived for solid plates without perforations.  
To account for the presence of holes, a correction is applied to the Young’s modulus.
Based on over 10 finite element simulations (using \textsc{CATIA}), a correction factor was determined for the Young modulus of the material: $E_{\text{effective}} = 0.85 \cdot E$.

It was also important to account for the wire elongation \( \Delta l \) under tension given by:
\begin{equation}
\Delta l = \frac{T \cdot L_0}{E \cdot A},
\end{equation}
with $T$ the tension force (N), $L_0$ the initial wire length (m), $E$ the Young’s modulus (Pa), and $A$ the cross-sectional area of the wire (m\textsuperscript{2}).

The overtensions estimated to ensure the final mechanical tension of 12~g after the assembly are summarized in Table~\ref{table:results overtension}. To validate this calculation, a finite element analysis was carried out using CATIA analysis, incorporating contact conditions between components. Moreover, an experimental test was performed on the detector structure, by applying a load of 36~kg with 50 tungsten wires, each tensioned at 720 g. The resulting axial deformation of the structure was measured and compared with numerical and analytical predictions. The maximum axial displacement recorded was 0.15$\pm 0.01$~mm, which is in good agreement with the 0.144~mm predicted by the finite element simulation and the 0.111~mm calculated through analytical methods. This comparison validates the accuracy of both the simulation and the simplified analytical approach within a reasonable margin.

\begin{table*}[t]
\caption{Results of the tension on wires and final displacements with overtension.}
\label{table:results overtension}
\centering
\begin{tabular}{llllllllll}
\hline\hline
Layer & Radius & Nb. of  & Initial  & Final  & Displacement  & Displacement  & Displacement \\
 & (mm) & wires & tension (g) & tension (g) & Back (µm) & Front (µm) & Total (µm) \\
\hline
1  & 30 &  94 & 14.3 & 11.99 & -81.69 & -110.56 & 192.25 \\
2  & 32 &  94 & 14.2 & 11.99 & -78.47 & -105.61 & 184.08 \\
3  & 34 &  94 & 14.1 & 11.99 & -75.23 & -100.72 & 175.96 \\
4  & 36 & 112 & 14.0 & 11.99 & -71.98 & -95.89  & 167.87 \\
5  & 38 & 112 & 13.9 & 11.99 & -68.56 & -90.92  & 159.48 \\
6  & 40 & 112 & 13.8 & 11.99 & -65.12 & -85.99  & 151.11 \\
7  & 42 & 112 & 13.7 & 11.99 & -61.66 & -81.08  & 142.73 \\
8  & 44 & 112 & 13.6 & 11.99 & -58.18 & -76.19  & 134.36 \\
9  & 46 & 144 & 13.5 & 11.99 & -54.67 & -71.31  & 125.98 \\
10 & 48 & 144 & 13.4 & 11.99 & -50.92 & -66.17  & 117.09 \\
11 & 50 & 144 & 13.3 & 12.00 & -47.15 & -61.04  & 108.20 \\
12 & 52 & 144 & 13.2 & 12.01 & -43.38 & -55.93  & 99.31  \\
13 & 54 & 144 & 13.1 & 12.01 & -39.60 & -50.84  & 90.44  \\
14 & 56 & 174 & 13.0 & 12.02 & -35.82 & -45.76  & 81.58  \\
15 & 58 & 174 & 12.9 & 12.03 & -31.85 & -40.47  & 72.32  \\
16 & 60 & 174 & 12.8 & 12.04 & -27.86 & -35.17  & 63.03  \\
17 & 62 & 174 & 12.6 & 11.95 & -23.92 & -29.93  & 53.85  \\
18 & 64 & 174 & 12.5 & 11.96 & -20.01 & -24.74  & 44.76  \\
19 & 66 & 198 & 12.4 & 11.97 & -16.14 & -19.58  & 35.72  \\
20 & 68 & 198 & 12.3 & 11.98 & -12.17 & -14.31  & 26.48  \\
21 & 70 & 198 & 12.2 & 11.99 & -8.24  & -9.09   & 17.33  \\
\hline
\end{tabular}
\end{table*}

\section{Prototypes}

Many prototypes have been developed over the years to prepare the construction of the ALERT detector. We report here the results for a couple of them that are most important and which results can be of more general interest.

\subsection{Mechanical tests of the wire chamber}
One of the key challenge for the detector was to ensure its durability in time and during transport. In particular, after the stringing in Orsay, France, the wire chamber needed to be transported to Newport News, VA, United States. To test the different attachment methods for the wires, we built a prototype with 50 wires of 30~cm length (CFW 2018) with various methods of attachment (glued, crimped, and both). We simulated transport conditions (by plane and truck) according to the \textsc{NF EN 60721-3-2} standard. The tests were conducted at the \textit{Institut d'Astrophysique Spatiale} in Orsay using an electro-dynamic shaker. The parameters used for the tests included sinusoidal vibrations (2–500 Hz, 5–500 Hz, 5–2000 Hz) and random vibrations (10–2000 Hz). Two tests were conducted: one in the direction perpendicular to the wires and the other along the wire axis. 

The results of these tests highlighted several key points. First, no wire broke during either test, demonstrating the robustness of the 30 µm aluminum wires under severe conditions. However, some wires were found to be loosened, and the epoxy glue failed in some places under the strongest vibrations. That motivated the choice to use crimping only. The test along the wire axis proved to be more demanding than the perpendicular test, probably because of the structural shape that amplifies the acceleration.

Another prototype, using the final structure of the detector, but made of only 800 wires was built and transported to Argonne National Laboratory in the United States. A reinforced box with foam padding was used to transport the detector and minimize the impact of shocks on the detector. While the main goal was to perform tests in a strong magnetic field, it also served as a test for the transportation of the detector. No wire was either broken or loosen during the transportation, and the prototype was then tested in a 3~T magnetic field with success. On the travel back to France, the detector still fared very well and no broken wire was found.

These tests validated the use of aluminum wires attached with crimping for the AHDC. While no major issues were identified to rule out their use, particular care was still needed to handle them due to their fragility.

\subsection{Instrumental test of the wire chamber}

 To validate the detection capabilities of our design, a prototype was tested on beam at the \textit{accélérateur linéaire et tandem à Orsay} (ALTO) in France. We used 8~to 15~MeV alpha and 18~MeV proton beams, as their energy is very similar to the one we want to eventually measure. The main difference being that here the beam is directly sent into the detector rather than in a target. To perform this test, the beam was defocused to hit a large area and cover the whole prototype. The prototype had only 11 active cells, but they were oriented in the direction of the beam, such that particles would go through many of them. 

\begin{figure}[tp]
    \centering
    \includegraphics[width=1\linewidth]{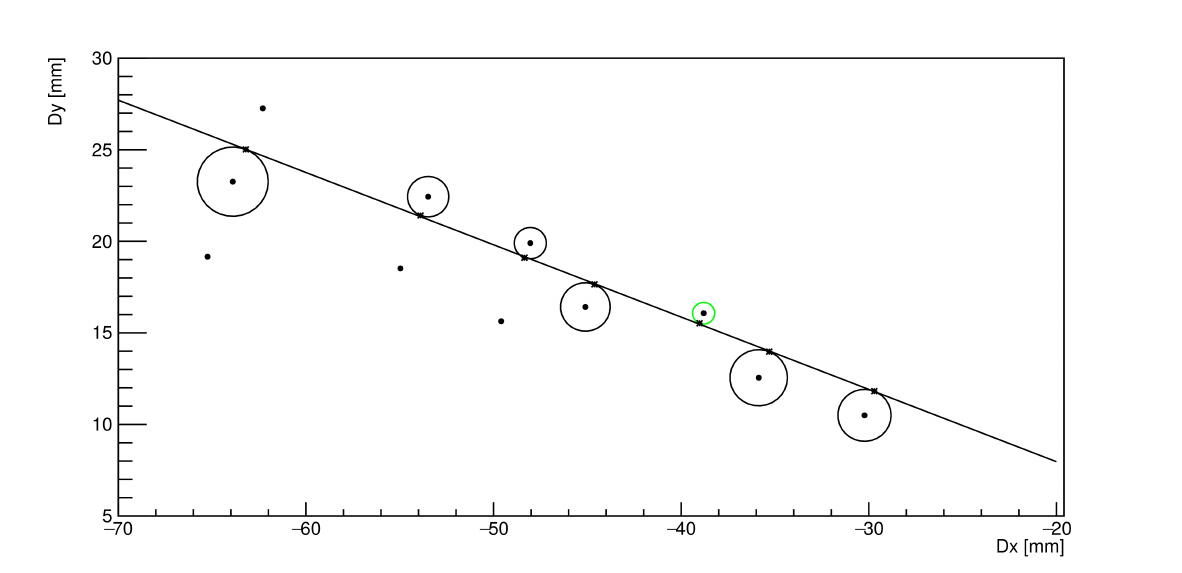}
    \caption{Representation of a reconstructed track in black. The circles represent the distance to the wires inferred from the time measurement.}
    \label{fig:ALTO_Track}
\end{figure}

\begin{figure}[tp]
    \centering
    \includegraphics[width=1\linewidth]{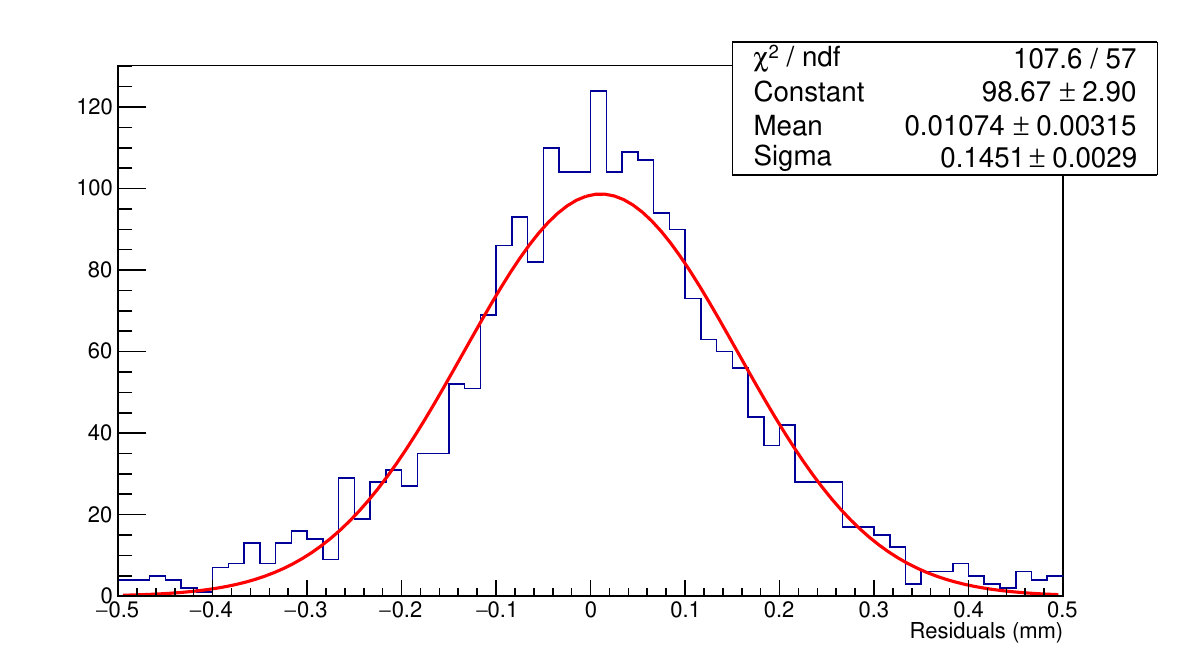}
    \caption{Residuals after track reconstruction (blue) with a Gaussian fit to estimate the resolution (red).}
    \label{fig:ALTOResiduals}
\end{figure}

The data acquisition was triggered with the self trigger capability of the DREAM ASIC, and more than 10 millions triggers were recorded over two weeks of data taking. We changed configuration on a regular basis to test different HV settings, beam intensities, and alternate between proton and alpha beams. The detector behaved very well and data aquisition went very well during that time. We reconstructed the straight tracks in the detector (there was no magnetic field), as the one shown in Fig.~\ref{fig:ALTO_Track}, with a simple linear fit. The residuals distribution extracted from the reconstruction procedure is shown in Fig.~\ref{fig:ALTOResiduals}. We observe around 150~µm resolution, which is very promising as our design goal was to be below 200~µm. Further studies of efficiency and gains have been carried out~\cite{causse:tel-03613763}, but they are tainted by gas leakage issues in the setup that lead to poor gas purity. Because of these issues, they are of little interest to the general reader and we will not report them in more details here. However, we can say that despite poor conditions and some inconsistencies, the detector always behaved better than our initial design goal.
 
Finally, during these tests, we sent high intensity beam to the prototype to test its behavior. Because of the defocussing of the beam, it is not possible to quantify precisely the maximum rates attained. So the beam intensity was increased until we had multiple particles in each cell for each beam bunch. These conditions lead to large radiation rate and sparking in the detector that could both damage it with time. We cannot make sense of the data because of the massive pile-up as expected, but after a couple of hours we came back to normal conditions and the detector appeared to perform exactly as before. This gave us confidence in the robustness of the detector for a long run with the high intensity beam at JLab.

\subsection{ATOF Prototype}

\begin{figure}[htbp]
    \centering
      \includegraphics[width=1\linewidth]{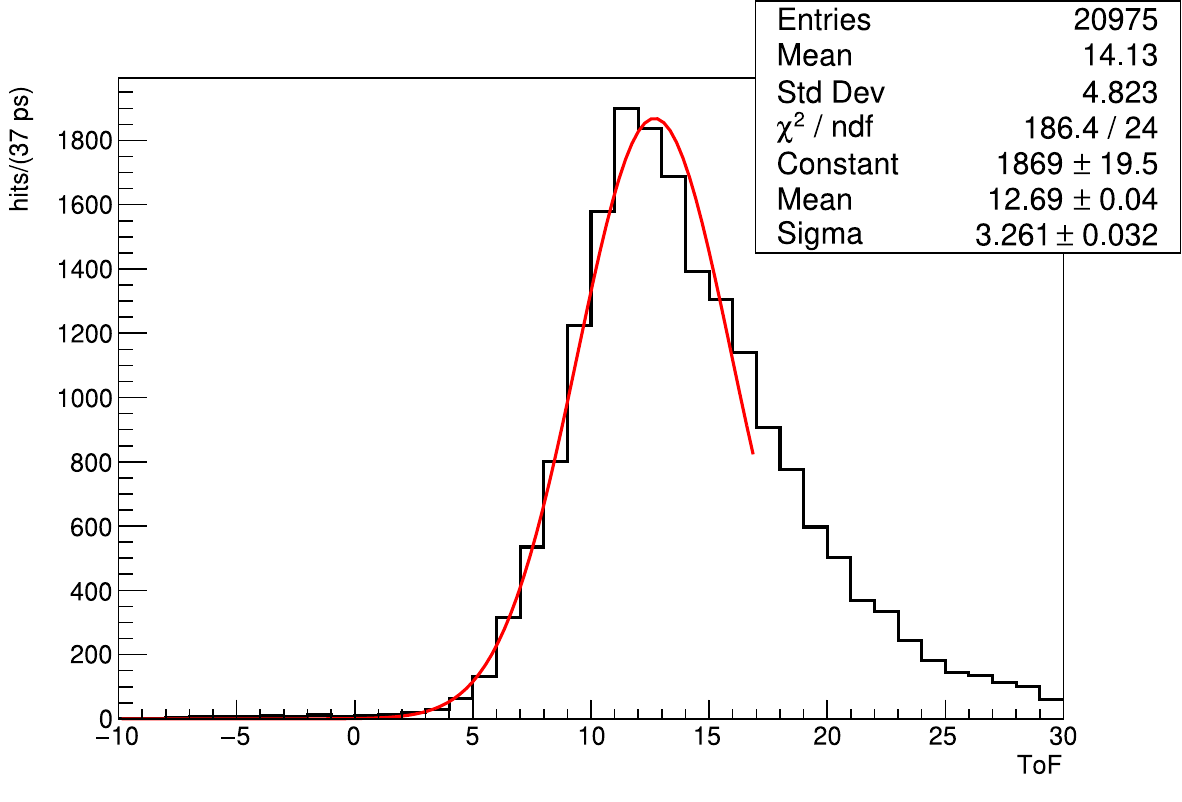}\\
      \caption{Wedge scintillator prototype TDC difference distribution using a $^{241}$Am alpha source.
    \label{fig:atoftimeres}}
\end{figure}

The ATOF time resolution was tested using an $^{241}$Am source and the 
Petiroc2A readout electronics by looking at the timing difference between to 
two SiPMs which were epoxied to the same scintillator wedge. A TDC difference 
distribution is shown in Fig.~\ref{fig:atoftimeres}. Repeating with a few 
different wedges, we found  single channel time resolution on the order of
$\sigma  \simeq 85 $ ps to $ 125$ ps. This demonstrated the wedge scintillator
system performance meeting the 150 ps time resolution specification.

\begin{figure}[htbp]
    \centering
      \includegraphics[width=1\linewidth]{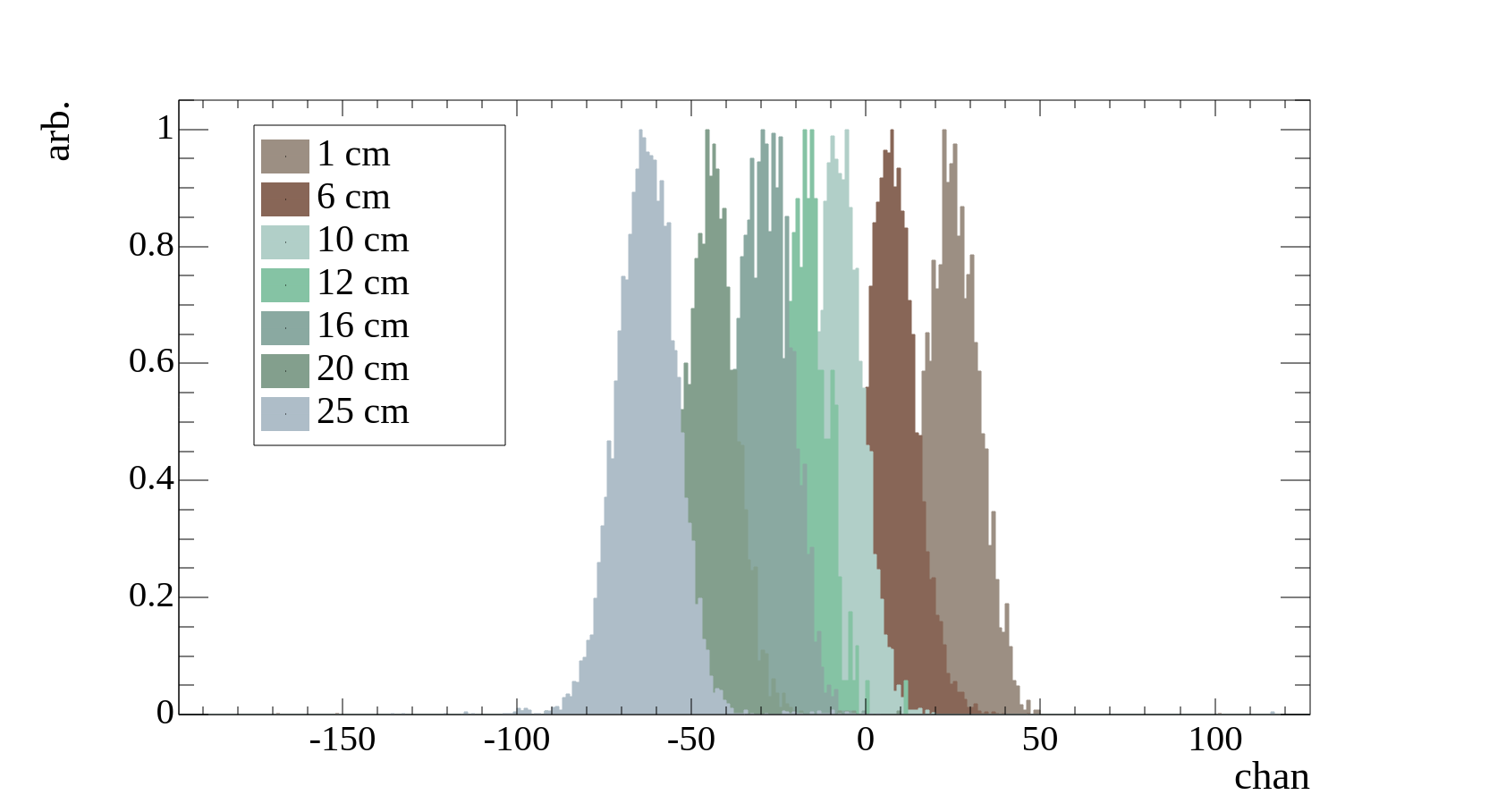}\\
      \caption{TDC difference between the bar SiPMs with $^{241}$Am alpha source positioned at various distances from the end of the scintillator bar.
    \label{fig:atofbartest}}
\end{figure}

To test the double ended SiPM readout of the bar scintillator, the radioactive 
source was placed at varying locations along the bar. The TDC time difference 
distributions are shown in Fig.~\ref{fig:atofbartest} where the position is 
clearly correlated with the peaks in the TDC difference distribution. 


\section{Detector assembly}

\subsection{ATOF assembly}
\label{sec:ATOFassembly}

The assembly of the ATOF modules started with wrapping the wedge scintillators 
in an enhanced specular reflector (ESR) to form a row.  Within a row, all ten 
wedge blocks are wrapped in a single, die-cut outer ESR with small trapezoidal 
sheets placed between adjacent blocks. The outer wrappers were custom made to 
leave holes on the top of the blocks for gluing to the SiPMs. To wrap them 
neatly, the pre-cut wrappers were pre-folded and placed into a small fixture 
designed to accept the wedges. Ten wedges were then inserted into this fixture 
and pressed into position. Next, the small trapezoidal sheets were placed 
between adjacent blocks. The remaining flaps on the outer wrapper were then 
folded over the top surface of the wedges and taped in place.  At this point, 
the open ends of the row were folded over and taped in place and the wrapping 
was complete. 

\begin{figure}[tp]
    \centering
    \includegraphics[width=1\linewidth]{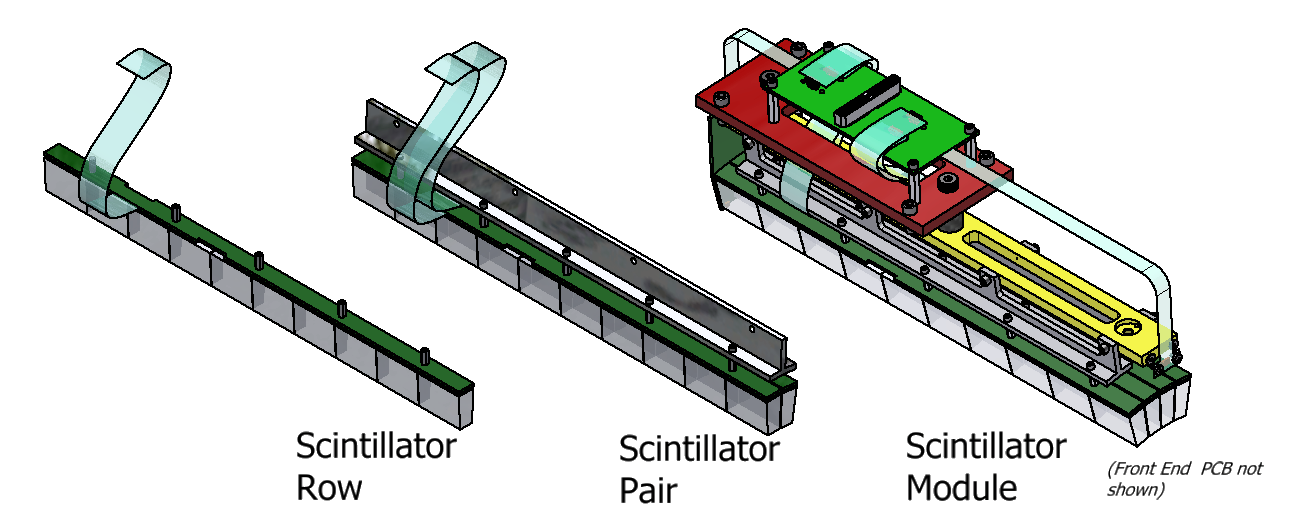}
    \caption{Schematic of the ATOF module sssembly flow.}
    \label{fig:ATOFassemb}
\end{figure}

Once wrapped, the row was inserted into another fixture and glued to the SiPMs 
using optical epoxy. A pneumatic glue machine was used to dispense a consistent 
and precise amount of glue onto each opening and then the PCB was lowered and 
clamped into position. Pairs of glued rows were then fastened to an aluminum 
bracket and two of these brackets were assembled into a module of 4 rows, as 
illustrated in Fig.~\ref{fig:ATOFassemb}. Next, the end PCBs were attached and 
connected to the flex portion of the patch PCB.  Finally, the scintillator bars 
were glued to the SiPMs on the end PCBs. 

\subsection{AHDC assembly}

The stringing of the AHDC took place between November 2023 and March 2024 in a temperature-controlled room maintained at 21°C. Wire assembly was performed by two operators, with dedicated tooling developed specifically for the process. 

\begin{figure}[tp]
    \centering
    \includegraphics[width=1\linewidth]{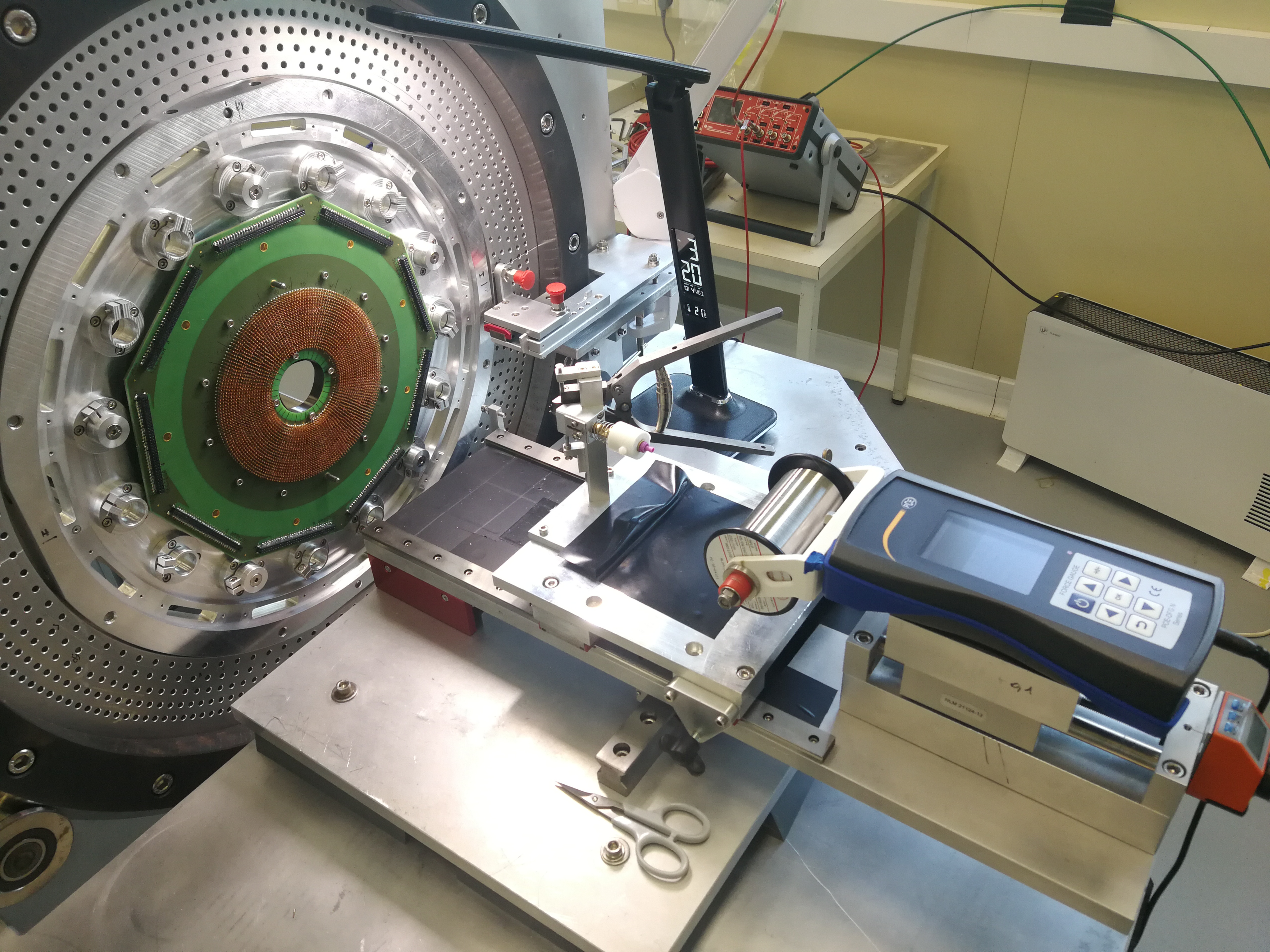}
    \caption{Setup of the entire tooling used for the assembly.}
    \label{fig:Setup of the entire tooling}
\end{figure}

For assembly, the AHDC was mounted on a circular aluminum flange that was rotated to align the detector in the same axis for the installation of each wire. The flange has concentric rows of holes used for precise alignment of the detector. The wire spool was fixed on a dedicated mechanical support connected to a dynamometer for fine adjustment of the wire tension. A picture of the assembly apparatus is shown in Fig.~\ref{fig:Setup of the entire tooling}. 

\begin{figure}[tp]
    \centering
    \includegraphics[width=1\linewidth]{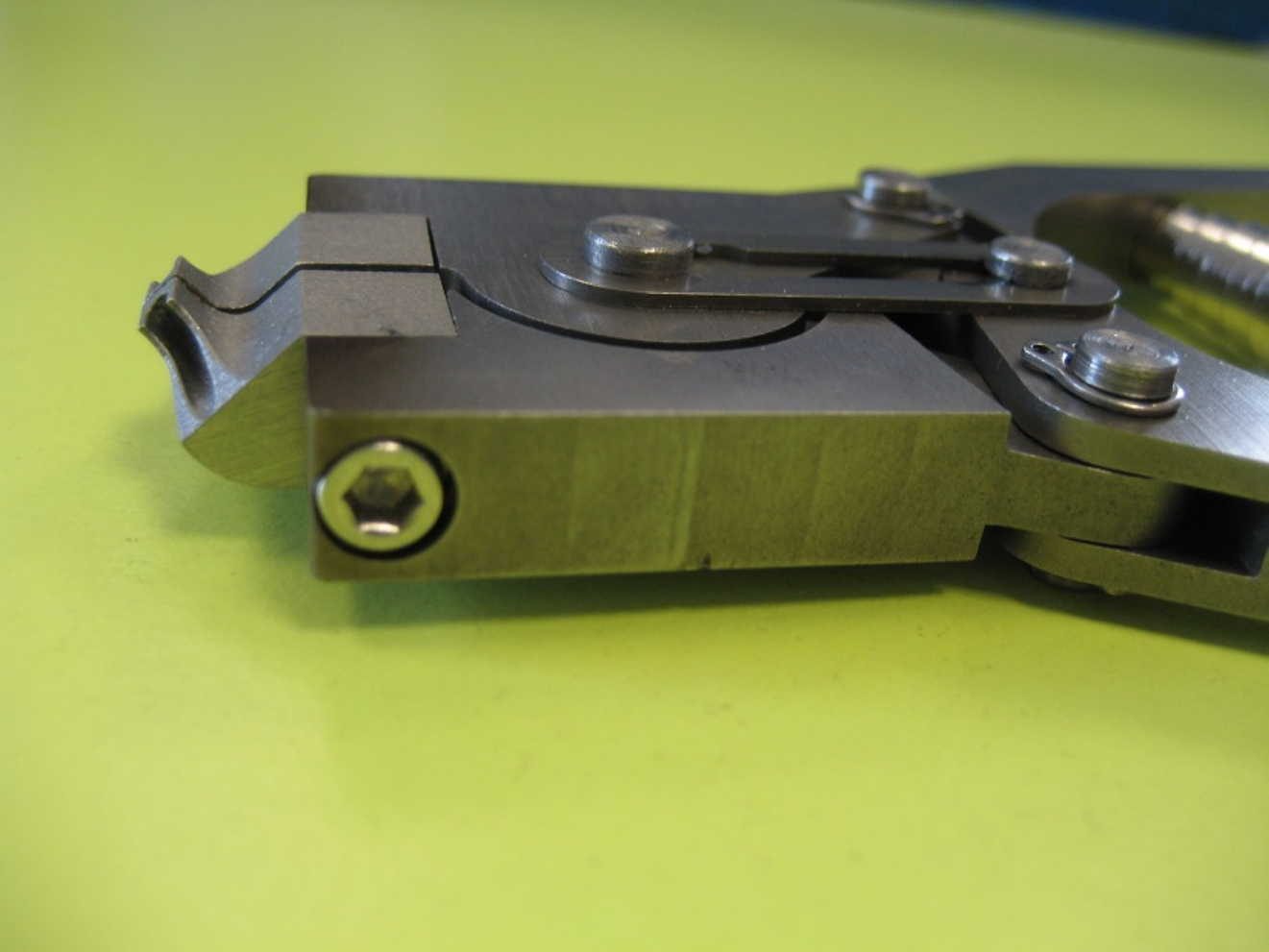}
    \caption{Mechanical plier with oblique jaws for copper pins (PCB side).}
    \label{fig:oblique jaws}
\end{figure}

Crimping was performed using custom pliers designed to automatically reopen at the end of the motion to avoid crushing the pin and maintain consistency. Inspired by tools developed at CERN and ILL, it features a specific kinematic mechanism limiting the jaw gap to 0.35~mm. On the front, a hand tool was used for the aluminum pins. On the back side, the copper pins were crimped with a similar plier, whose jaws were angled to allow wire passage (Fig.~\ref{fig:oblique jaws}). Although operated manually, this tool was mounted on the table to ensure precise alignment with the pins.

The assembly sequence begins with manually threading the wire through the detector and left protruding for the insertion into the front-side aluminum pin. Crimping of the aluminum pin is performed, after which the pin is reseated in the ceramic flange by putting tension on the wire. The micrometric stage is retracted until the target load is reached. The second pin is then crimped and the excess wire trimmed.

\begin{figure}[tp]
    \centering
    \includegraphics[width=1\linewidth]{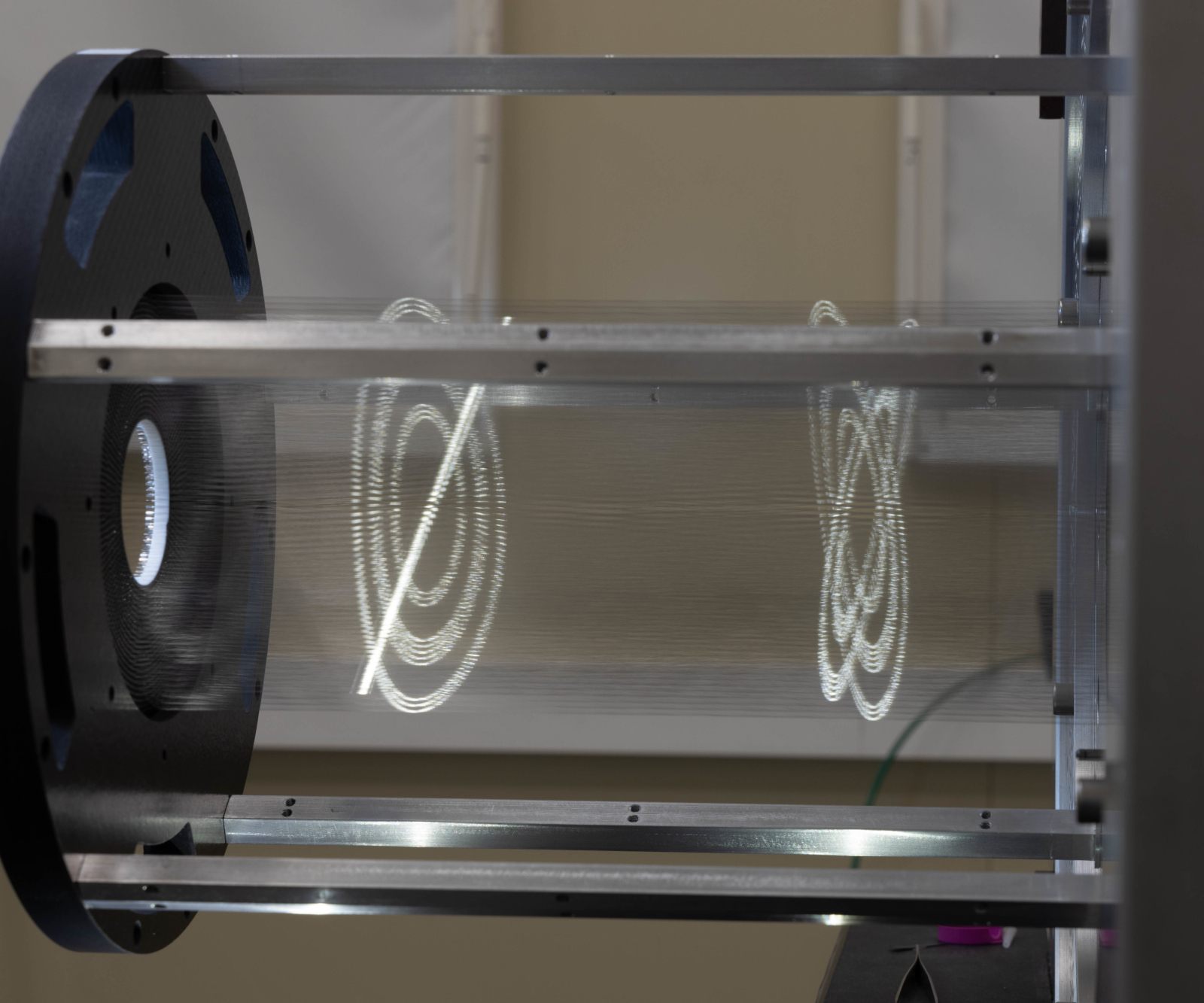}
    \caption{The AHDC at the end of the assembly of the 3,026 aluminum wires. The light reflections on the wires allow to visualize the five superlayers and their stereoangle.}
    \label{fig:AHDC-light}
\end{figure}

During assembly, a few errors and wire breakings occurred, they required the removal and reinsertion of the wires. This adjustment was carried out without any significant issues, except for the fact that the affected copper pins were not soldered back. The complete assembly data was logged, including tension measurements and corrective actions. All wires were installed, with 131 (4.3\%) necessitating a replacement of their copper pin. We show the AHDC at the end of the stringing process in Fig.~\ref{fig:AHDC-light}, all wires tensioned and crimped into position. 

The detector was then transported in a custom-designed flight case, tailored to its dimensions and lined with protective foam on all sides. The chosen transport strategy was to travel with the case in the cabin, rather than placing it in the baggage hold. The flight case was secured directly on a seat using a safety strap, ensuring safe and stable transportation.

\subsection{ALERT Assembly and Installation} 

The ATOF and ALERT support structure were built at Argonne National Laboratory 
and the AHDC at \textit{Laboratoire de Physique des 2 infinis Irène 
Joliot-Curie}, they were all shipped to JLab for final assembly in a clean room. The ATOF 
modules were mounted on the AHDC structure using the same rotating setup used 
for the stringing. Then, the detector was attached to its support structure, and
the target installed in its center. Finally, the gas enclosure was installed and
sealed around the detectors.

The ALERT support structure consists of a G10 tube with holes for accessing 
the inside which contains a section of the beam pipe going down to the target (see
Fig.~\ref{fig:ALERT Overview}). The support tube sits on cantilever attached to the top 
of a rail mounted frame which is used for insertion of the detector in CLAS12.
The structure holds a number of locations for survey tooling 
used for insertion of the assembly in CLAS12 and its alignment on the beam line.   

Because the drift gas is mostly helium and the gas enclosure is relatively thin, 
efforts were made to protect the photomultiplier tubes which are used in CLAS12 
detector subsystems located near ALERT. To mitigate the 
possibility of contaminating the PMTs with helium, a large diameter air blower  
was connected to the upstream end of the ALERT support tube, which after 
cabling, was sealed to be air tight. The 8-inch blower ensured a slight depression
was maintained in the support tube. This served the dual purposes of moving cooling 
air across the ATOF front readout electronics through openings located near the
downstream mounting plate and capturing helium leaking from the gas enclosure.

During the assembly and commissioning process, a couple of events led to breaking wires. First, a target failure during a pressure test led to the breaking of a wire that could be repaired. Second, high sparking rates during the commissioning led to the failure of another wire. This one was extracted but could not be replaced due to its placement in the middle of the detector.

During the experiment, following an emergency ramp-down of the solenoid magnet, very high rate of sparking was imposed on the AHDC, which led to the breaking of a wire. It could not be replaced but was extracted from the detector without issues. Also one of the ATOF module stopped functioning following the failure of some electronics, likely due to radiation damage. The module was replaced without issues.

\section{Summary}

The ALERT development represents a significant advancement in detector capabilities for the CLAS12 spectrometer at JLab. By integrating a hyperbolic drift chamber and a time-of-flight scintillator array, ALERT achieves precise detection of low-energy nuclear fragments while maintaining compatibility with high-energy particle measurements. Its design overcomes the limitations of previous designs and opens many opportunities to study new physics with CLAS12. 

The AHDC’s density of 24 wires/cm$^2$ allows for a compact design, and minimizes drift time. The ATOF system allows for precise particle identification and mitigates pile-up through time-of-flight and energy loss measurements. The mechanical structure was optimized for minimal material interference with the forward high energy particles detected by CLAS12.

Alongside the design of ALERT, we presented our extensive prototyping and validation program, including mechanical vibration and beam tests. They confirmed the robustness of the wire chamber and the effectiveness of the crimping process for thin aluminum wires. The assembly, conducted under controlled conditions, ensured precise wire tensioning and alignment. Finally, the detector proved to have reliable operation in the demanding experimental environments of our fixed target experiment.

In summary, ALERT’s innovative design addresses critical challenges in nuclear physics experiments, setting a new benchmark for low-energy recoil tracking. Future work will focus on detailing its calibration, resolution, and particle identification performances.


\section{Acknowledgments}
This material is based upon work supported by the U.S. Department of
Energy, Office of Science, Office of Nuclear Physics, under contract
number DE-AC02-06CH11357. This work has received funding from the 
European Research Council (ERC) under the European Union’s Horizon 
2020 research and innovation programme (Grant agreement No. 804480).
This material is based upon work supported by the U.S. Department of 
Energy, Office of Science, Office of Nuclear Physics under Contract 
No. 89243126CSC000213. 

The authors also thank Shoji Uno from Institute of Particle and Nuclear Studies, KEK, Tsukuba, Japan as well as Bruno Guérard and Jean-Claude Buffet from Institut Laue-Langevin, Grenoble, France, for sharing their invaluable knowledge about crimping wires.

\bibliographystyle{unsrt}
\bibliography{biblio}


\end{document}